\documentclass[11pt]{article}
\usepackage{fullpage}
\usepackage[utf8]{inputenc}
\usepackage{mathpazo}
\usepackage{booktabs} %
\usepackage{nicefrac}
\usepackage{url}
\usepackage[dvipsnames]{xcolor}
\usepackage{pdfpages}

\usepackage[font=small]{caption}

\usepackage{amsmath,amsthm,aliascnt}
\usepackage{amssymb}
\usepackage{enumitem}
\usepackage{bold-extra}
\usepackage{graphicx}
\usepackage[numbers]{natbib}

\definecolor{DrexelBlue}{HTML}{003058}
\definecolor{commentblue}{HTML}{2A6EC7}
\usepackage{hyperref}
\hypersetup{
  colorlinks=true,
  linkcolor=DrexelBlue,
  citecolor={YellowOrange!85!black},
  urlcolor=commentblue
}

\usepackage[nameinlink, capitalise]{cleveref}

\newtheorem{theorem}{Theorem}[section]
\newaliascnt{corollary}{theorem}
\newtheorem{corollary}[corollary]{Corollary}
\aliascntresetthe{corollary}
\newaliascnt{lemma}{theorem}
\newtheorem{lemma}[lemma]{Lemma}
\aliascntresetthe{lemma}
\newaliascnt{claim}{theorem}

\aliascntresetthe{claim}
\newaliascnt{assumption}{theorem}

\aliascntresetthe{assumption}
\newaliascnt{remark}{theorem}
\newtheorem{remark}[remark]{Remark}
\aliascntresetthe{remark}
\newtheorem{definition}{Definition}[section]
\newtheorem{observation}{Observation}[section]

\newaliascnt{example}{theorem}
\newtheorem{example}[example]{Example}
\aliascntresetthe{example}

\crefname{observation}{Observation}{Observations}
\Crefname{observation}{Observation}{Observations}

\newcommand{\p}{\mathbb{P}}

\newcommand{\high}{\textsc{High}}
\newcommand{\low}{\textsc{Low}}

\newcommand{\select}{\textsc{accept}}
\newcommand{\pass}{\textsc{reject}}
\newcommand{\fp}{f}
\newcommand{\fn}{k}
\newcommand{\win}{\text{win}}

\newcommand{\observe}{\text{Ignoring}}
\newcommand{\accept}{\text{Trusting}}

\newcommand{\hist}{h}

\newcommand{\selects}{accepts}
\newcommand{\passes}{rejects}

\title{When to Trust a Signal:
Optimal Stopping Beyond Secretaries}

\date{}

\author{%
\begin{tabular}{cc}
\begin{minipage}[t]{0.4\textwidth}\centering
Vasilis Gkatzelis\\
\small Drexel University\\
\small\href{mailto:gkatz@drexel.edu}{gkatz@drexel.edu}
\end{minipage}
&
\begin{minipage}[t]{0.4\textwidth}\centering
Renato Paes Leme\\
\small Google Research\\
\small\href{mailto:renatoppl@google.com}{renatoppl@google.com}
\end{minipage}
\\[8ex]
\begin{minipage}[t]{0.4\textwidth}\centering
Xizhi Tan\\
\small Stanford University\\
\small\href{mailto:xizhi@stanford.edu}{xizhi@stanford.edu}
\end{minipage}
&
\begin{minipage}[t]{0.4\textwidth}\centering
Sergei Vassilvitskii\\
\small Google Research\\
\small\href{mailto:sergeiv@google.com}{sergeiv@google.com}
\end{minipage}
\end{tabular}%
}

\begin{document}

\maketitle
\begin{abstract}
    In the classic secretary problem, $n$ candidates arrive in random order and our goal is to hire the best one. For each interviewed candidate, we observe a ``best-so-far'' signal, a binary indicator of whether they are better than all previous ones, and we need to make an irrevocable decision either to hire them and terminate the search, or to reject them and keep searching. This signal is used as a test regarding whether the current candidate is the best one overall, and its false negative rate is zero: a candidate that is not best-so-far cannot be the best one overall. On the other hand, its false positive rate is strictly decreasing over time: the probability that a best-so-far candidate is the best one overall decreases with the number of previous candidates that we are comparing them to. 
    
    We introduce a broad class of optimal stopping problems defined by the false negative and false positive rates of the binary signals available in each round. This framework captures several variants of the secretary problem as special cases, and it provides a closed-form characterization of the optimal policy for any problem within this class. We then use this characterization to analyze a non-trivial extension of the secretary problem involving two interviewers with a quota on the number of candidates they can interview. Each interviewer provides a best-so-far signal relative to the candidates they previously interviewed, and we must decide which interviewer(s) to assign to each round, e.g., one or both of them can interview a given candidate. Each assignment yields a different signal vector which, in turn, determines the optimal policy. Using our characterization, we identify the optimal assignment as a function of the interviewers’ quota. Finally, we extend our framework to settings with multiple independent signals per round.

\end{abstract}
\vspace{1cm}
\setcounter{tocdepth}{2} %
\thispagestyle{empty}
\setcounter{page}{0}

\newpage

\section{Introduction}
The secretary problem describes one of the most basic instances of decision making under uncertainty: $n$ candidates arrive one at a time in random order, and the interviewer needs to make an irrevocable decision whether to hire or continue interviewing, knowing only whether the current candidate is the best seen so far. The interviewer wants to hire the best candidate, so the binary {\em best-so-far} signal they receive in each round is used as a test of whether the current candidate is the best overall: it has a zero false negative rate (a candidate who is not best-so-far is definitely not best overall) and a decreasing false positive rate (a best-so-far candidate after evaluating multiple others is more likely to be the best overall). In this work, we consider a much broader family of optimal stopping problems induced by a vector of independent signals that the decision-maker is provided with, each with its own false negative and false positive rate. Our first goal in this setting is to understand the following question:

\begin{center}
\emph{When is such a binary signal reliable enough to justify a stopping decision?}
\end{center}

Specifically, what does the optimal stopping policy look like for each signal vector? For the signal vector of the secretary problem we know that the optimal policy evaluates roughly $n/e$ candidates and then accepts the first one that is best-so-far. In fact, this type of \emph{threshold policy} turns out to be optimal in many optimal stopping problems. This makes sense whenever the false negative rate is zero and the false positive rate is decreasing: since the signal becomes better over time, if we are willing to rely on it in some round, we will also be willing to rely on it in future rounds. However, what happens if we move beyond signals that improve over time?

Beyond settings in which the signal vector is fixed and the goal is simply to identify the optimal policy, we also consider settings in which the decision-maker can choose the signal vector that they desire, aiming to then use the optimal policy for it. For example, this bilevel optimization problem arises in a well-motivated variant of the secretary problem involving \emph{two} interviewers (rather than one):
there are $n$ candidates and two interviewers, each of whom can interview only $\nicefrac{n}{2}$ of the candidates. Rather than facing a predetermined assignment of candidates to interviewers, we are allowed to choose a schedule (assigning each candidate $i\in \{1,\dots, n\}$ to interviewer $A$ or $B$). 
Each interviewer observes the relative rank of the candidates they interviewed but we cannot compare candidates interviewed by two different interviewers. Given the signal vector that this induces, we can then choose an optimal stopping policy.
As a test to our intuition, would either of the following two potential schedules yield a strictly higher chance of hiring the top secretary? 
$$ABABABAB...AB\qquad \text{or} \qquad AAAA...ABBBBB...B$$
In fact, since the interviewers cannot observe each other's candidates, does the assignment of candidates to interviewers even matter?

\subsection{Our Results}

We study a variety of optimal stopping problems with binary signals. We characterize the optimal policy for settings with a fixed set of signals, and we identify both the optimal assignment and the optimal policy for bilevel problems where the signals are induced by the chosen schedule.

\vspace{0.3cm}
\noindent\textbf{Binary Signals (\cref{sec:opt_policy}).}
We first characterize the optimal stopping policy for a fixed sequence of history-independent binary signals defined by their false-positive rates $\mathbf{f}$ and false-negative rates $\mathbf{k}$. Using backward induction on the scaled optimal success probability, we derive a simple linear recurrence (\cref{thm:backwardinduction}) that yields an explicit optimal stopping policy (\cref{thm:optimalpolicy}).

\vspace{0.3cm}
\noindent\textbf{Disjoint Interviewer Scheduling (\cref{sec:two_interviewers}).}
We next apply this characterization to the bilevel problem of scheduling two interviewers with a disjoint assignment. Each interviewer has a quota of $qn$ for $q \in (0, 1/2]$, and at most one interviewer evaluates each candidate. Every disjoint assignment induces a fixed false-positive sequence, specifically, a shuffle (order-preserving interleaving) of two copies of $(1, \frac{1}{2}, \dots, \frac{1}{qn})$ together with unassigned rounds. The signal vector that the assignment induces is independent of the stopping policy that is used, so the two levels of optimization decouple: the assignment reorders a fixed collection of signal qualities, and \cref{sec:opt_policy} directly yields the optimal stopping policy for the induced signals. We show that the alternating assignment $A, B, A, B, \dots$ is equivalent to the two-queue parallel secretary model of Feldman and Tennenholtz~\cite{FT12}, 
and the equivalence also extends to recover the uneven-queue model of Ding et al.~\cite{DLW25}. Our main result here identifies the optimal disjoint assignment, the corresponding optimal stopping policy, and the resulting success probability for each $q\in (0, 1/2]$.

\vspace{0.3cm}
\noindent\textbf{Overlapping Interviewer Scheduling (\cref{sec:overlap}).}
We then consider the more demanding scheduling problem that allows both interviewers to evaluate the same candidate. Unlike the disjoint assignment setting---where every assignment merely reorders a fixed collection of false-positive rates---here the assignment and stopping policy no longer decouple, because the chosen policy can actually alter the quality of future signals. For example, consider any fixed assignment that assigns both interviewers to some candidate. Unless this candidate is best-so-far for both interviewers, she should be rejected (they are clearly not best overall). However, whether the policy would hire or not when the candidate is best-so-far for both has impact on the false-positive rates of subsequent signals. Specifically, if the policy would, indeed, hire in that case, then rejecting that candidate implies that this condition was violated and reveals additional information for subsequent rounds (see \cref{ex:overlap}).
Despite this added complexity, we show that an optimal schedule still decomposes cleanly into a small number of contiguous blocks (\cref{thm:overlap_structure}). 
This structural reduction allows us to derive the exact optimal size of each block for every $q \in (0, 1]$, as well as the corresponding optimal schedule and success probability  (\cref{thm:optimaljoint}). 

\vspace{0.3cm}
\noindent\textbf{Multiple Independent Signals (\cref{sec:more_signals}).}
Finally, we extend our backward-induction recurrence to settings with multiple conditionally independent binary signals per round (\cref{thm:multiplesignal}). Applied to the secretary problem augmented with an external classifier whose true and false-positive rates may vary arbitrarily over time (\cref{cor:time_varying_opt}), this directly recovers the static two-threshold advice characterization of D\"utting et al.~\cite{DLLV24} (\cref{cor:static_prediction}) without relying on factor-revealing linear programs, while allowing the analysis of other interesting settings with dynamic advice.
\par
\subsection{Related Work}

The secretary problem is arguably one of the most studied problems in the field of online optimization. Originally popularized by Martin Gardner in his Scientific American column~\cite{gardner1960mathemagical}, the problem and the optimal stopping policy---which succeeds with probability approaching $1/e$---are due to \citet{dynkin1963optimum}. Since its inception, a vast body of work has extended the problem along multiple dimensions, primarily by providing the decision-maker with a richer information space.

A standard generalization involves assuming candidate qualities are drawn i.i.d. from a known distribution (often uniform on $[0,1]$). This ``full information'' variant was solved by Gilbert and Mosteller~\cite{gilbert1966recognizing}, who demonstrated that the success probability increases to approximately $0.58$. Other informational relaxations include models where the decision-maker has access to a set of sample candidates a priori to estimate the distribution~\cite{kaplan2020competitive,correa2020secretary}, or models where the evolution of candidate qualities follows a Markov process or random walk~\cite{hlynka1988secretary,dutoit2009selling,yam2009two}.

Most recently, the literature has turned toward the framework of algorithms with machine-learned advice~\cite{lykouris2018competitive,purohit2018improving}, where an algorithm is augmented with a (potentially noisy) prediction to improve performance beyond worst-case bounds. In the context of optimal stopping, Antoniadis et al.~\cite{antoniadis2020secretary} studied the secretary problem with advice for value maximization. Closest to our setting is the work of D{\"u}tting et al.~\cite{DLLV24}, who proposed a unified framework for the secretary problem where the interviewer receives an explicit signal about candidate quality (e.g., a noisy binary classifier). They utilized the factor-revealing Linear Programming technique---originally applied to secretary problems by Buchbinder et al.~\cite{buchbinder2014secretary}---to characterize memoryless optimal policies. In their work, the basic ability of the interviewer to judge whether the candidate is ``best so far'' was left unchanged. Instead, we completely replace the interviewer's signal structure.

Antoniadis et al.~\cite{antoniadis2020secretary} also applied the  ``learning-augmented framework'' to secretaries, studying models where the advice predicts the maximum value. Building on this line of inquiry, Fujii and Yoshida~\cite{fujii2023secretary} investigated a variant where the decision-maker receives a predicted value $\hat{v}_i$ for every candidate. They proposed an algorithm that balances trusting the predictions (consistency) with a fallback to Dynkin's rule (robustness).
Most recently, Karisani et al.~\cite{KDBHM26} extended this framework to a setting where the decision-maker uses predictions to choose the interview order. Their work demonstrates that controlling the arrival order based on predictions can significantly enhance performance beyond the limits of random arrival models.

Among the many variations of secretaries, our two-interviewer model is most structurally similar to a class of variations where candidates belongs to disjoint groups and cannot be compared across them. While they share this fundamental information constraint, our approach differs in its focus on choosing the interviewer assignment and optimizing the stopping policy.

\citet{FT12} study a parallel secretary problem in which candidates are
divided into equal-sized queues, each handled by a different
interviewer; \citet{DLW25} extend this model to queues of unequal sizes.
As we show in \cref{sec:disjoint}, the two-queue parallel secretary problem corresponds
to a particular assignment in our two-interviewer framework. Applying
our general characterization to this assignment recovers the optimality
results of these works. Interestingly, this connection also shows that the parallel restriction
reduces performance: for two equal-sized queues, the optimal success
probability is $0.25$, whereas assigning the interviewers
\emph{sequentially} is strictly better and achieves approximately
$0.265$.

\citet{CCDN21} consider the Multi-Color Secretary Problem where candidates belong to intrinsic groups (colors) and arrive in a uniform random order where candidates from different groups cannot be compared against each other. The problems are different because they assume the interleaving of groups is random, whereas we treat the deployment of interviewers as a design variable. This distinction is most visible in the optimal stopping thresholds. In their randomly mixed setting, the optimal policy for groups with equal priors ($p_1=p_2=0.5$) is symmetric, meaning the algorithm applies the same time threshold to every color. In contrast, our sequential framework proves that the optimal policy, given the optimal assignment, is highly asymmetric: even with equal quotas ($n/2$), the first interviewer must adopt a much stricter threshold ($\approx 53\%$ rejection ) than the second ($\approx 37\%$ rejection).

\citet{GKMN08,KLVV11} study secretary selection over a partially
ordered set, in which some pairs of candidates can be ranked while
others are incomparable. Candidates arrive in a uniformly random
order, and the objective is to select any maximal element---a candidate
that is not dominated by any other candidate. Their setting differs
from ours in both the objective and the source of incomparability. In
their model, the comparison relationships are fixed in advance,
whereas in our model they are determined by how candidates are
assigned to interviewers. Moreover, they seek any maximal element,
while we seek the unique globally best candidate. Their results
therefore do not correspond directly to an assignment in our model.

\section{Preliminaries}

We consider a setting where $n$ candidates\footnote{As is common in this literature, we focus on the asymptotic regime, where $n\to \infty$. This allows us to characterize the structure of optimal stopping policies without being distracted by integrality issues, as in Dynkin~\cite{dynkin1963optimum}.} arrive sequentially in a uniform random order, and among them is a single ``target'' candidate that we wish to select. When each candidate arrives, we receive a binary signal regarding whether they are the target candidate, and we need to make an irrevocable decision to either select the current candidate (in which case the process terminates), or to reject and proceed to the next one. Our objective is to design a policy that maximizes the probability that the target candidate is selected. 

\vspace{0.1cm}
\noindent\textbf{Indexing Rounds Backwards.}~
In \cref{sec:opt_policy}, we provide a characterization of the optimal policy for this class of problems using backward induction, so it is convenient to index time backwards, based on the \emph{number of remaining rounds $r$}, so that the first candidate arrives at $r=n$, the last one arrives at $r = 1$ and, in general, the $i$-th candidate arrives at round $r=n+1-i$. Therefore, at each round $r$, there are $n-r$ candidates that arrived before round $r$ and $r-1$ that arrive after it. 

\vspace{0.1cm}
\noindent\textbf{Binary Signals and Signal Quality.}~
We cannot directly observe whether each arriving candidate is the target candidate or not.
Instead, at each round $r$ we receive a binary signal $\sigma_r \in \{\text{\high}, \text{\low}\}$. A \high\ signal suggests that the candidate may be the target, while a \low\ signal suggests otherwise. While the signal is not guaranteed to be accurate, it is correlated with the unknown ground truth. We characterize the reliability of these signals using two \emph{signal quality vectors}, $\mathbf{f}$ and $\mathbf{k}$, which capture the false positive and false negative rates, respectively (formally defined in \cref{sec:opt_policy}).

\noindent\textbf{Stopping Policy and Objective.}~
A stopping policy determines the action to be taken at each round $r$ (if that round is reached) using as input that round's signal $\sigma_r$. The available actions are
\begin{itemize}
\vspace{-0.1cm}
\item \textbf{\select:} Accept the current candidate and terminate the process immediately.
\vspace{-0.1cm}
\item \textbf{\pass:} Reject the current candidate and proceed to round $r-1$.
\end{itemize}
Actions are irrevocable; a rejected candidate cannot be recalled in future rounds. The objective is to maximize the probability of selecting the target candidate. Following \citet{DLLV24}, such policies are also known as \emph{memoryless}, since they are independent from past signals. As we show in \cref{sec:opt_policy}, this restriction is without loss of generality in the binary-signal model introduced in that section: conditioning on past signals cannot improve the optimal success probability.

Depending on whether the policy ignores or follows the signal at round $r$, we define:
\begin{itemize}
\vspace{-0.1cm}
    \item \textbf{\observe\ round:} The policy chooses to \pass\ the candidate regardless of the signal (even if $\sigma_r = \text{\high}$). Therefore, the policy waits for a later round.
    \vspace{-0.1cm}
    \item \textbf{\accept\ round:} The policy trusts the signal, choosing to \select\ if $\sigma_r = \text{\high}$ and to \pass\ if $\sigma_r = \text{\low}$. 
    \end{itemize}
\vspace{-0.15cm}
A \emph{threshold policy} is one where the signal is ignored for a sequence of candidates and then trusted for all subsequent ones.
\vspace{-0.1cm}

\section{Optimal Policy for History-Independent Binary Signals}\label{sec:opt_policy}

In this section, we define a variety of optimal stopping problems, determined by the type of binary signal available in each round. We summarize the information provided by these signals using two reliability vectors, $\mathbf{f}$ (false positive rates) and $\mathbf{k}$ (false negative rates), and for \emph{any} such vectors we characterize the optimal policy.
Specifically, we obtain a simple linear recurrence for the optimal success probability at any given round, which implies the optimal policy. 

This general characterization serves as the foundation for the applications analyzed in subsequent sections, such as the disjoint two-interviewer problem (\cref{sec:two_interviewers}), which generalizes the \emph{two-queue parallel secretary problem} with one hiring slot \cite{FT12,DLW25}
; we then extend this characterization to address the more challenging overlapping-assignment setting in \cref{sec:overlap}.
In \cref{sec:more_signals}, we extend our characterization to multiple independent signals and analyze the secretary problem with additional time-varying predictions, which generalizes the secretary with static-quality prediction \cite{DLLV24}.

\noindent\textbf{Signal Model.}~
Let $r^*$ denote the round where the target arrives, and let $\mathcal{H}_r = (\sigma_n, \dots, \sigma_{r+1})$ be the signal history before round $r$ (with $\mathcal{H}_n$ empty). Since rounds are indexed backwards, $r^* < r$ means that the target arrives after round $r$.
For $1\le s\le r$, we call $\eta$ a \emph{realizable history} given $r^*=s$ if $\p[\mathcal{H}_r = \eta, r^* = s] > 0$. We first study binary signals parameterized by known rate vectors $(\mathbf{f}, \mathbf{k})$. Each equality below holds for every history $\eta$ realizable given the specified target round.
\begin{itemize}
\item The \emph{false-positive rate} $f_r$ is the probability of a \high\ signal at round $r$ when the target arrives in any fixed later round $s$, for every realizable history $\eta$:
\begin{equation*}\label{eq:fdef}
    f_r := \p[\sigma_r=\text{\high}\mid \mathcal{H}_r = \eta, r^*=s]
    \qquad (1\le s<r\le n).
    \tag{$\mathbf{f}$ Def}
\end{equation*}
\item The \emph{false-negative rate} $k_r$ is the probability of a \low\ signal when the target arrives at round $r$, for every realizable history $\eta$:
\begin{equation*}\label{eq:kdef}
    k_r := \p[\sigma_r=\text{\low}\mid \mathcal{H}_r = \eta, r^*=r]
    \qquad (1\le r\le n).
    \tag{$\mathbf{k}$ Def}
\end{equation*}
\end{itemize}
 In other words, these signals are \emph{history-independent} as long as the target has not passed ($r^* \le r$): the distribution of $\sigma_r$ does not depend on the prior history $\mathcal{H}_r$ or on which later round $s < r$ holds the target. For any $s\le r$, each earlier round $j>r$ precedes the target, so the likelihood of a history $\eta$ given $r^*=s$ is the product of $f_j$ for its \high\ signals and $1-f_j$ for its \low\ signals. Thus the same histories are realizable for every $s\le r$. We place no restriction on signals after the target has passed ($r^* > r$).

As a concrete example, consider the classic secretary problem, where the target is the best candidate overall and the signal is \high\ if and only if the current candidate is best-so-far. When the target arrives ($r^* = r$), it is always best-so-far regardless of $\mathcal{H}_r$, giving zero false negatives ($\mathbf{k} = \mathbf{0}$). Conditioned on $r^* = s$ for any $s < r$, the first $n-r+1$ candidates arrive in a uniformly random order, so the round-$r$ candidate is best-so-far with probability $f_r = 1/(n-r+1)$, independently of $\mathcal{H}_r$ and $s$. Subsequent sections present further examples of this framework.

\vspace{0.1cm}
\noindent\textbf{Optimal Policy.}~
We construct the optimal policy via backward induction. To this end, we first define the optimal success rate at each round $r$ using appropriate conditioning, as follows:
\begin{definition}[Optimal Success Rate]\label{def:opt_success}
    For each round $r$, let $g_r$ denote the probability that the optimal policy will select the target candidate, conditioned on 
\begin{enumerate}
    \item the target candidate being one of the last $r$ candidates and
    \item the optimal policy not hiring any of the first $n-r$ candidates.
\end{enumerate}
By definition, $g_1 = 1$, since the conditioning for $r=1$ implies that the target candidate is the last one and that the optimal policy does not hire any of the first $n-1$ candidates, so it selects the target. 
\end{definition}

Our objective is to maximize $g_n$. However, our characterization becomes much more elegant if we let $G_r=r\cdot g_r$ and focus on the policy that maximizes $G_n=n\cdot g_n$, which is equivalent to maximizing $g_n$ for any given $n$. The following theorem provides a simple backward induction step that readily determines the value of $G_r$ for each round $r$. All the missing proofs can be found in \cref{app:structural}.

\begin{theorem}\label{thm:backwardinduction}
Given signal quality vectors $\mathbf{\fp}$ and $\mathbf{\fn}$, we can compute the optimal policy and the optimal success rate via the following recurrence: %
\[ G_1 = 1, \quad \text{and} \quad  G_r = \max\{1-k_r, f_r \cdot G_{r-1}\} + \max\{k_r, (1-f_r)\cdot G_{r-1}\}.\]
\end{theorem}
We note that $G_r \geq 1$ for all $r$.

\begin{observation}\label{obs:flip}
    Without loss of generality we can assume that $k_r +f_r \leq 1$ for every round $r$. 
\end{observation}

The proofs use the following conditioning event.

\vspace{0.1cm}
\noindent\textbf{The Implicit Condition ($\mathcal{E}_r$).}~ Throughout this section, our analysis at round $r$ is conditioned on the event $\mathcal{E}_r$, that the target candidate is one of the last $r$ candidates (i.e., in rounds $r, r-1, \dots, 1$).
Therefore, all probabilities defined in this section are conditioned on $\mathcal{E}_r$. Note that if $\mathcal{E}_r$ does not hold, the target has already been rejected, and the probability of success is zero, regardless of policy.

Apart from allowing us to determine the  success probability of the optimal policy for any signal vector, \cref{thm:backwardinduction} also reveals the structure of the optimal policy. Specifically, the next theorem characterizes the optimal decision for each round $r$ using a simple inequality. $G_{r-1}$ captures the ``opportunity cost'' of accepting at round $r$, while $\nicefrac{1-k_r}{f_r}$ captures how strong the signal is in that round. The optimal policy accepts iff it receives a high signal and $\nicefrac{1-k_r}{f_r}$ is at least $G_{r-1}$.

\begin{theorem}\label{thm:optimalpolicy}
    Assume, without loss of generality, that $k_r + f_r \leq 1$. A optimal policy will \select\ at $r\geq 2$ if and only if it receives a \high\ signal and
    \[f_r \cdot G_{r-1}\leq 1 - k_r.\]
\end{theorem}

When there are no false negatives ($\mathbf{k}=\mathbf{0}$), \cref{thm:backwardinduction} simplifies to
\begin{equation}\label{eq:special_case_Gr}
    G_1=1,\qquad G_r=G_{r-1}+\max\{1-f_rG_{r-1},0\}\quad(r\ge2).
\end{equation}
In this case, the policy in \cref{thm:optimalpolicy} yields a threshold whenever signal quality improves over time.

\begin{lemma}\label{lem:threshold_optimality}
Suppose there are no false negatives and the false-positive rates weakly decrease in arrival order. Then a threshold policy is optimal.
\end{lemma}
\begin{proof}
By \eqref{eq:special_case_Gr}, $G_{r-1}$ weakly decreases in arrival order. Since $f_r$ does too and both factors are nonnegative, once $f_rG_{r-1}\le1$ holds, it continues to hold at every subsequent round with $r\ge2$. By \cref{thm:optimalpolicy}, we can therefore ignore the signal up to a threshold and then accept on \high. At $r=1$, a policy that reaches the last candidate selects that candidate.
\end{proof}

\begin{figure}[t]
\vspace{-0.3cm}
\centering
\includegraphics[width = 0.65 \textwidth ]{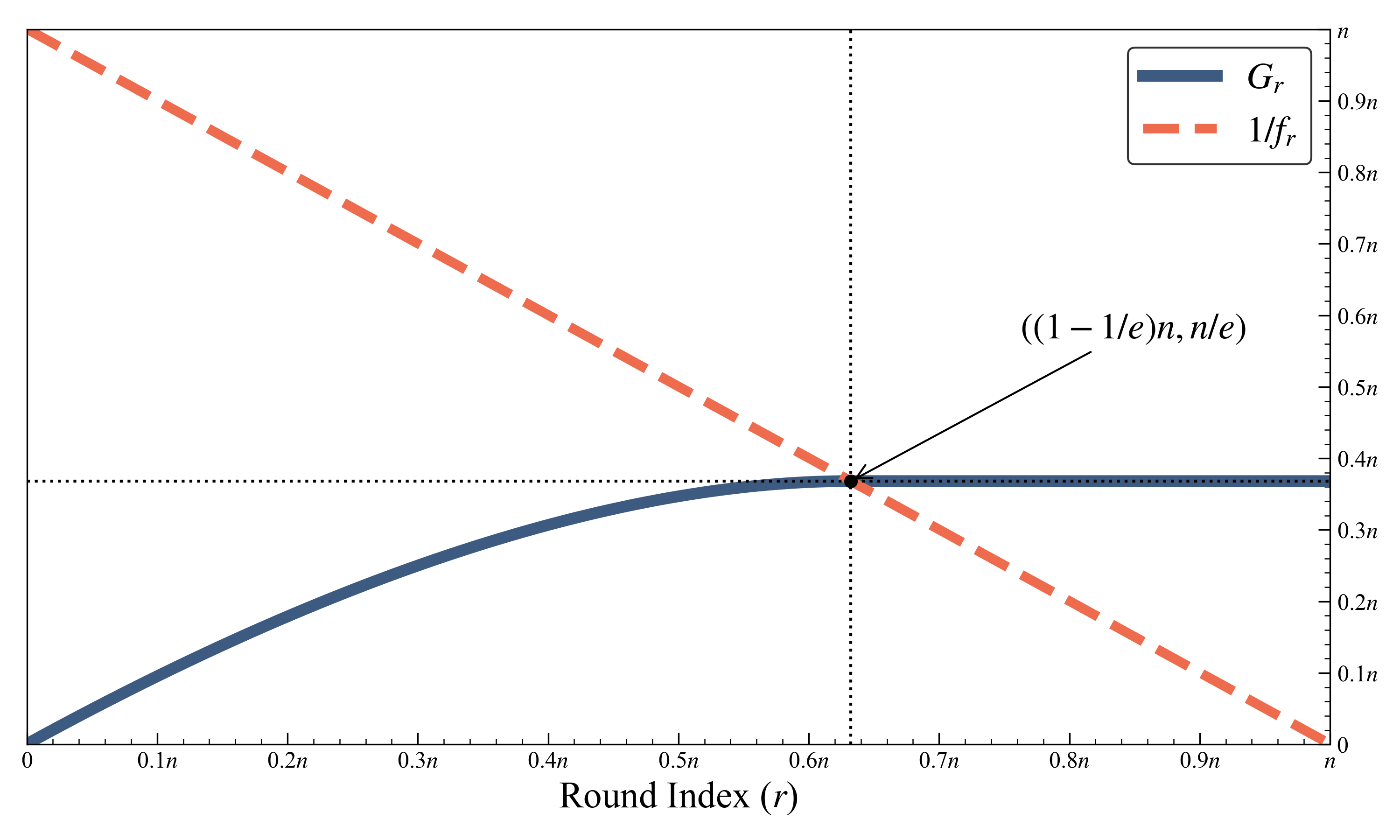}
\caption{The values of $G_r$ for the classic secretary problem (in blue) and the false positive rate $f_r$ (in orange) are both weakly increasing in $r$, so $G_r$ and $1/f_r$ cross only once. This verifies that the optimal policy is to reject for $r\geq (1-1/e)n$ (i.e., during the first $n/e$ rounds) and accept on a \high\ signal in all other rounds. \label{fig:secretary1}}
\vspace{-0.3cm}
\end{figure}

\section{The Secretary Problem with Two Interviewers}\label{sec:two_interviewers}

The secretary problem assumes that a single interviewer can evaluate \emph{all} the candidates, but in large-scale hiring processes it is impossible for a single person to interview every applicant. Instead, organizations use more than one interviewer, each assigned to a subset of the candidates. 

To demonstrate the benefits of our characterization from Section~\ref{sec:opt_policy}, we analyze the case of two interviewers, $A$ and $B$, each of whom can interview a fraction $q \in (0,1 ]$ of the $n$ candidates. When a single interviewer is assigned to some round, they generate a single \high\ signal if and only if the current candidate is best-so-far among the candidates that the \emph{same interviewer} evaluated in the past. If both interviewers are assigned to the same round, they generate a \high\ signal if and only if the candidate is best-so-far compared to the \emph{union} of the candidates that they each interviewed.

This setting gives rise to an interesting algorithmic question: 

\vspace{0.05cm}

\begin{center}
\emph{Who should interview in each round, and when should we accept a candidate,\\ to maximize the probability of selecting the best candidate?}    
\end{center}

\vspace{0.05cm}

Specifically, our goal is to determine a \emph{schedule}, consisting of an interviewer \emph{assignment} and a \emph{stopping policy}. An assignment is a sequence $(I_n,\ldots,I_1)$ with $I_r\subseteq\{A,B\}$ specifying which interviewers evaluate the candidate in round $r$, subject to each interviewer evaluating at most $qn$ candidates. The policy specifies whether to accept or reject the candidate at each round $r$ given the signal value in that round. We seek a schedule that maximizes the probability of selecting the best candidate.

We consider two settings, depending on whether the assignment may place both interviewers in the same round. In this section, we derive an optimal schedule among those with \emph{disjoint assignments}, where at most one interviewer can be assigned to each round ($|I_r|\le 1$). As we show below, every disjoint assignment induces a fixed signal quality vector $(\mathbf{f}, \mathbf{k})$ satisfying the model of \cref{sec:opt_policy}, independently of the stopping policy; this decouples the problem into optimizing over the \emph{assignment} (hence the induced signal vectors) and applying \cref{sec:opt_policy} to obtain the optimal policy (which is optimal even among history-dependent policies). In \cref{sec:overlap}, we consider the more challenging setting of \emph{overlapping assignments}, where both interviewers may be assigned to the same round.




At this point, we would like to urge the reader to think about what they believe the optimal assignment may look like for each of these two settings. For example, consider a disjoint assignment setting where $q=0.5$, i.e., each interviewer can be assigned to $n/2$ rounds. Since the two interviewers can never overlap, they cannot learn anything from each other. \emph{Does the order in which we assign them matter, or would any order yield the same probability of success? If the order matters, would it be better for the two interviewers to alternate or to each be assigned to contiguous rounds?}

\subsection{Disjoint Interviewer Assignments}
\label{sec:disjoint}

We first consider the setting in which each candidate can be evaluated
by at most one interviewer. Crucially, any fixed disjoint assignment fits directly into the framework of \cref{sec:opt_policy}. Whenever interviewer $v \in \{A, B\}$ evaluates a candidate after having previously interviewed $x$ candidates, the false-negative rate is zero ($k_r = 0$), and conditional on the target arriving in any later round $s < r$, the current candidate is best among $v$'s $x+1$ evaluated candidates with probability $f_r = 1/(x+1)$. Because $A$ and $B$ evaluate disjoint subsets of candidates whose relative rankings are mutually independent under uniform random arrival, this probability is independent of both the prior signal history $H_r$ and the target's exact later position $s < r$ (unassigned rounds carry no information and correspond to $f_r = 1$, $k_r = 0$). Each disjoint assignment therefore induces a fixed false-positive vector $\mathbf{f}$, specifically, a shuffle of two copies of $(1, \frac{1}{2}, \dots, \frac{1}{qn})$ together with unassigned rounds. As a consequence, \cref{sec:opt_policy} immediately gives its corresponding optimal stopping policy.

Because every disjoint assignment draws from the same collection of false-positive rates and the interviewers cannot communicate relative rankings, it is impossible to compare a ``best-so-far'' candidate of interviewer $A$ with candidates evaluated by interviewer $B$. This may suggest that the assignment has no effect on the success probability. However, this turns out to be false.

As a baseline, consider the alternating assignment
$A,B,A,B,\ldots,$
in which the two interviewers are assigned to candidates in turn. This
particular assignment is equivalent to the \emph{parallel-secretary
model} studied by \citet{FT12}, where candidates are partitioned
uniformly into two queues, one interviewer processes each queue in
random order, candidates can be compared only within the same queue,
and the two queues compete for a single shared hiring position.
Applying the results of \cref{sec:opt_policy} to the signal
sequence induced by this fixed assignment recovers the optimal policy
for the two-queue parallel-secretary problem.

\begin{example}
\label{obs:parallel-alternating}
Suppose that $q=1/2$ and the interviewers are assigned alternately,
$A,B,A,B,\ldots$. The optimal asymptotic probability of selecting the
best candidate under this assignment is
$
\frac14.
$
More precisely, the optimal policy ignores the first half
of each interviewer's assigned candidates and then selects the first
subsequent candidate receiving a \high\ signal.
\end{example}

\begin{remark}[The two-queue parallel-secretary model \cite{FT12,DLW25} as a special case]
\label{rem:parallel-special-case}
To see the equivalence, consider a uniformly random partition
of the candidates into two queues, together with independent random
orders within the queues. This construction induces the same
distribution over ordered interviewer histories as a uniformly random
permutation whose candidates are assigned alternately to $A$ and $B$.
Serializing the candidates at each queue position in the fixed order
$A$ followed by $B$ therefore produces exactly the alternating
assignment above. A formal coupling is given in
\cref{lem:parallel-alternating-coupling}. Consequently, \cref{obs:parallel-alternating} implies that
the optimal asymptotic success probability in the two-queue
parallel-secretary problem is
$
\frac14,
$
which matches the result of Corollary~3.9 of \cite{FT12} for $d = 2$. 

The same correspondence extends to the uneven-queue model of
\citet{DLW25}: queue lengths $n_1\le n_2$ correspond, after
serialization, to the fixed assignment
$(A,B)^{n_1}B^{n_2-n_1}$. Applying the recurrence of
\cref{sec:opt_policy} to its induced signal sequence recovers
Theorem~4 of \cite{DLW25}; see also
\cref{lem:parallel-alternating-coupling}.
\end{remark}

\begin{lemma}[Parallel queues as fixed assignments]
\label{lem:parallel-alternating-coupling}
Let two parallel queues have lengths $n_1\le n_2$, where
$n=n_1+n_2$. After serializing each shared queue position in the order
$A$ followed by $B$, the ordered interviewer histories have the same
distribution as those induced by the fixed assignment
\[
(A,B)^{n_1}B^{n_2-n_1}
\]
applied to a uniformly random permutation.

Writing $\rho=n_1/n$, the optimal asymptotic success probability under
this assignment is
\[
V_{\mathrm{par}}(\rho)=
\begin{cases}
\dfrac{1-\rho}{e},
    & 0\le \rho\le \dfrac{1}{e+1},\\[8pt]
\dfrac{\rho}
{\,2-\ln\!\left(\dfrac{1-\rho}{\rho}\right)},
    & \dfrac{1}{e+1}\le \rho\le \dfrac12.
\end{cases}
\]
Consequently, this fixed-assignment problem recovers Theorem~4 of
\citet{DLW25}. When $\rho=1/2$, it reduces to the alternating
assignment and gives $V_{\mathrm{par}}(1/2)=1/4$.
\end{lemma}

\begin{proof}
Fix two ordered lists
\[
(a_1,\ldots,a_{n_1})
\qquad\text{and}\qquad
(b_1,\ldots,b_{n_2}).
\]
Under a uniformly random partition into queues of sizes $n_1$ and
$n_2$, followed by independent random orders within the queues, these
lists occur with probability
\[
\binom{n}{n_1}^{-1}\frac{1}{n_1!}\frac{1}{n_2!}
=\frac{1}{n!}.
\]
This is also the probability that a uniformly random permutation,
assigned according to $(A,B)^{n_1}B^{n_2-n_1}$, produces these two
ordered interviewer histories. The two constructions therefore induce
the same distribution.

The resulting false-positive sequence is
\[
\mathbf f=
\left(
1,1,\frac12,\frac12,\ldots,
\frac1{n_1},\frac1{n_1},
\frac1{n_1+1},\ldots,\frac1{n_2}
\right),
\qquad
\mathbf k=\mathbf 0.
\]
Thus, the recurrence of \cref{thm:backwardinduction} yields a
threshold policy.

First suppose that $n_1\le n_2/e$. The threshold lies after the shorter
queue has ended. The policy therefore rejects every candidate in the
shorter queue and applies the classical secretary policy to the longer
queue. Its success probability is
\[
\frac{n_2}{n}\cdot\frac1e
=\frac{1-\rho}{e}.
\]

Now suppose that $n_1\ge n_2/e$. Let $T$ be the number of candidates
initially rejected in each queue. If the target occurs at a shared
queue position $j\le n_1$, reaching it requires the best preceding
candidate in each queue to occur among the first $T$ positions. If it
occurs in the longer queue after position $n_1$, the corresponding
probabilities are $T/n_1$ for the shorter queue and approximately
$T/j$ for the longer queue. Hence
\[
P(T)
=
\frac{2}{n}\sum_{j=T+1}^{n_1}
\left(\frac{T}{j}\right)^2
+
\frac{1}{n}\sum_{j=n_1+1}^{n_2}
\frac{T}{n_1}\frac{T}{j}
+o(1).
\]
Writing $t=T/n$ and taking the asymptotic limit gives
\[
P(t)
=
2t-
\frac{2-\ln\!\left(\frac{1-\rho}{\rho}\right)}{\rho}\,t^2.
\]
This strictly concave expression is maximized at
\[
t^*
=
\frac{\rho}
{2-\ln\!\left(\frac{1-\rho}{\rho}\right)},
\]
which is feasible precisely when $\rho\ge1/(e+1)$. Substitution yields
\[
P(t^*)=
\frac{\rho}
{2-\ln\!\left(\frac{1-\rho}{\rho}\right)}.
\]
At $\rho=1/2$, we obtain $t^*=1/4$, meaning that half of each queue is
initially rejected, and the resulting value is $1/4$.

The parallel policy’s fixed within-position tie-breaking is reproduced
by serializing $A$ before $B$. Events in which both candidates at an
accepted queue position receive a \high\ signal have total probability
$O(1/n)$ and hence do not affect the asymptotic value.
\end{proof}

The parallel assignment turns out not to be optimal when the assignment order is a
design choice. The main result of this section shows that assigning the
two interviewers in consecutive blocks maximizes the limiting success probability and strictly improves on alternation in that limit.

\begin{theorem}[An Optimal Schedule for Disjoint Assignments]
\label{thm:optimalassignment}
For two disjoint interviewers with quota $qn$ each and fixed $0<q\le 1/2$, an
asymptotically optimal assignment, up to exchanging the labels of the interviewers, is
    \[
\underbrace{\varnothing,\ldots,\varnothing}_{(1-2q)n},
\underbrace{A,\ldots,A}_{qn},
\underbrace{B,\ldots,B}_{qn},
\]
where $\varnothing$ denotes no interviewer. 
Thus, the
first $(1-2q)n$ candidates are unassigned, followed by one consecutive
block of $qn$ candidates to $A$ and one consecutive block of
$qn$ candidates to $B$.
Together with this assignment, the following policy defines an asymptotically optimal schedule. It rejects every unassigned candidate.
\begin{itemize}
    \item The optimal policy \passes\ the first
    $e^{-(1-e^{-1})}\approx0.5315$ fraction of $A$'s candidates,
    irrespective of their signals, and then \selects\ the first
    subsequent candidate assigned to $A$ that receives a \high\ signal.
    \item If the process reaches $B$'s block, the policy \passes\ the
    first $e^{-1}\approx0.3679$ fraction of $B$'s candidates and then
    \selects\ the first subsequent candidate receiving a \high\ signal.
    \item The optimal asymptotic success probability is
    \[
    q e^{-(1-e^{-1})}\approx0.5315q.
    \]
\end{itemize}
\end{theorem}

For $q=1/2$, the theorem gives
$
\frac12e^{-(1-1/e)}
\approx0.2657
>
\frac14.
$
Thus, sequential assignment strictly improves on the parallel
assignment. The policy uses a higher threshold in the first interviewer's block because
selecting a candidate in the first block forfeits the opportunity
provided by the entire second block. In the second block there is no such
opportunity cost, so the policy uses the classical $1/e$ threshold.

We defer the proofs to \cref{app:disjoint} and provide a proof sketch here.
The signal generated by the $i$-th candidate assigned to either
interviewer has false-positive rate $1/i$ and no false negatives.
Consequently, every disjoint assignment induces a shuffle of two copies
of the fixed vector
$
\left(1,\frac12,\ldots,\frac{1}{qn}\right).
$
Reading this shuffle backward, \cref{thm:2assignment-nonoverlap} uses the adjacent exchange in \cref{lem:swap} to gather each interviewer's rounds into one block. Moving unassigned rounds to the beginning affects the success probability by at most $1/n$. To derive
the stopping policy under this assignment, we prove
\cref{lem:segment_value}, which telescopes the recurrence for
$G_r$ across consecutive \accept\ rounds assigned to the same
interviewer. Applying the Lemma to the optimal block assignment induces the stated thresholds and the success probability.

\subsection{Signal Vectors and a Useful Lemma}
Unlike the single-interviewer case, the false-positive rate $f_r$ at round $r$ now depends on which interviewer(s) are assigned to that round, and on the number of distinct candidates that the assigned interviewer(s) evaluated in the past. We let $\hist^A_r$ and $\hist^B_r$ denote the number of candidates evaluated by Interviewer A and B, respectively, prior to the round $r$. We also refer to $\hist^A_r$ and $\hist^B_r$ as the interviewers' \emph{history sizes}. 

In a disjoint assignment, each round is assigned to $A$, to $B$, or to neither interviewer.
    If $A$ is assigned to round $r$, the current candidate is compared
    with the $\hist^A_r$ candidates previously evaluated by $A$. A
    \high\ signal is returned if and only if the current candidate is
    best among the $\hist^A_r+1$ candidates. Hence the false-positive
    rates are
    \[
    f^A_r=\frac{1}{\hist^A_r+1},
    \qquad
    f^B_r=\frac{1}{\hist^B_r+1}.
    \]

    If no interviewer is assigned, we receive no information ($f^{\emptyset}_r = 1$). 
Whenever an interviewer is assigned, the false-negative rate is zero
($\mathbf k=\mathbf0$): if the current candidate is best overall, they
must be best-so-far for the assigned interviewer. Consequently, each
disjoint assignment simply chooses a \emph{shuffle} of the two fixed sequences
\[
1,\frac12,\ldots,\frac{1}{qn}
\qquad\text{and}\qquad
1,\frac12,\ldots,\frac{1}{qn}.
\]

\paragraph{A Useful Lemma}

The following lemma allows us to directly derive the way in which the $G_r$ value changes in the two-secretary setting after a sequence of consecutive \accept\ rounds with the same assignment. Note that a \accept\ round is a round where the optimal policy would choose to \select\ if it receives a \high\ signal. In an interviewer schedule, a \emph{phase} consists of consecutive rounds with the same assigned interviewers and the same policy rule.

\begin{lemma}\label{lem:segment_value}

Consider a phase of \accept\ rounds assigned to the same interviewer
$v\in\{A,B\}$, and let $r_\text{start}$ and $r_\text{end}$ denote the
starting and ending rounds of that sequence, respectively, where
$r_\text{start}\ge r_\text{end}$. If we let $\hist$ denote $\hist^v$,
then the $G_\text{start}$ and $G_\text{end}$ values satisfy

$$G_{\text{start}} \geq \frac{\hist_{\text{start}}}{\hist_{\text{end}}} G_{\text{end}} + \hist_{\text{start}} \ln\left(\frac{\hist_{\text{end}}}{\hist_{\text{start}}}\right),$$
where $\hist_\text{start}$ and $\hist_{\text{end}}$ is the history size at the beginning and end of these consecutive rounds, respectively.
\end{lemma}
\begin{proof}
Consider any $r\in [r_{\text{end}}, r_{\text{start}}]$, and recall that $G_r$ represents the expected number of wins given that $r$ candidates remain. Since $r$ is an \accept\ round, the policy always \select\ upon receiving a \high\ signal. Thus, the recurrence from Equation \eqref{eq:special_case_Gr} simplifies to: $$G_r = 1 + (1 - f_r) G_{r-1}.$$ 

We proceed by backward induction from $r_\text{end}$ to $r_\text{start}$. 
In round $z = r_\text{end}+1$, we have $\hist_z = \hist_{\text{end}} - 1$ and $f_z = \frac{1}{\hist_z+1} = \frac{1}{\hist_{\text{end}}}$. Substituting this into the recurrence yields the value for this previous step, denoted $G_{\text{end}+1}$: 
$$G_{\text{end}+1} = 1 + \left(1 - \frac{1}{\hist_{\text{end}}}\right) G_{\text{end}} = 1 + \frac{\hist_{\text{end}} - 1}{\hist_{\text{end}}} G_{\text{end}}.$$
Divide the entire equation by 
$h_z = \hist_{\text{end}} - 1$:$$\frac{G_{\text{end}+1}}{\hist_{\text{end}} - 1} = \frac{1}{\hist_{\text{end}} - 1} + \frac{G_{\text{end}}}{\hist_{\text{end}}}.$$
This relation holds for any arbitrary round $\ell \in [r_{\text{end}}, r_{\text{start}}]$: 
if $G_\ell$ is the value at history $h_\ell$, and $G_{\ell-1}$ is the value at history $h+1$ (the next step), then:$$\frac{G_\ell}{h_\ell} - \frac{G_{\ell-1}}{h_\ell+1} = \frac{1}{h_\ell}.$$
We sum this telescoping difference over rounds in the sequence, indexed by $j$ from $r_{\text{end}} + 1$ to $r_{\text{start}}$:$$\sum_{j=r_{\text{end}}+1}^{r_{\text{start}}} \left( \frac{G_j}{\hist_j} - \frac{G_{j-1}}{\hist_{j-1}} \right) = \sum_{j=r_{\text{end}}+1}^{r_{\text{start}}} \frac{1}{\hist_j}.$$
The left side collapses to $\frac{G_{r_{\text{start}}}}{\hist_{r_{\text{start}}}} - \frac{G_{r_{\text{end}}}}{\hist_{r_{\text{end}}}}$.
For the right side, observe that the history values $\{\hist_j\}$ for $j \in [r_{\text{end}}+1, r_{\text{start}}]$ range from $\hist_{r_{\text{end}}+1} = \hist_{\text{end}} - 1$ down to $\hist_{r_{\text{start}}} = \hist_{\text{start}}$. Thus:$$\frac{G_{\text{start}}}{\hist_{\text{start}}} - \frac{G_{\text{end}}}{\hist_{\text{end}}} = \sum_{h=\hist_{\text{start}}}^{\hist_{\text{end}}-1} \frac{1}{h}.$$
Multiplying by $\hist_{\text{start}}$ and using the logarithmic lower bound for the harmonic sum $\sum_{x=a}^{b-1} \frac{1}{x} \ge \ln(b/a)$:$$G_{\text{start}} = \frac{\hist_{\text{start}}}{\hist_{\text{end}}} G_{\text{end}} + \hist_{\text{start}} \sum_{h=\hist_{\text{start}}}^{\hist_{\text{end}}-1} \frac{1}{h} \geq \frac{\hist_{\text{start}}}{\hist_{\text{end}}} G_{\text{end}} + \hist_{\text{start}} \ln\left(\frac{\hist_{\text{end}}}{\hist_{\text{start}}}\right).$$
Note that the inequality becomes tight as $n \rightarrow \infty$.
 \end{proof}

\paragraph{Exchanging consecutive rounds.}
We first establish the optimal assignment order.

We may fill both quotas: assigning an unused round to an interviewer weakly lowers the false-positive rate there and at that interviewer's subsequent rounds. For the exchange argument, define $H_0=1$ and $H_r=T_{f_r}(H_{r-1})$ at every round, using the formal rate $1/i$ for an interviewer's $i$-th candidate and $1$ for an unassigned candidate. Under the paper's terminal condition $G_1=1$, we have $0\le H_1-G_1\le1$. Since $T_f(x)=\max\{x,1+(1-f)x\}$ is nondecreasing and $1$-Lipschitz, $0\le H_n-G_n\le1$.

\begin{lemma}\label{lem:swap}
Suppose there are no false negatives. Consider consecutive rounds $r_\ell\ge2$ and $r_e=r_\ell+1$, with $r_e$ earlier in arrival order. If $f_{r_e}<f_{r_\ell}$, swapping these two rates weakly decreases the optimal success probability.
\end{lemma}
\begin{proof}
Write $a=f_{r_e}$, $b=f_{r_\ell}$, and $x=G_{r_\ell-1}$. The continuation value $x$ is the same in both instances. Put $M=\max\{x,1+(1-a)x\}$. Since $a<b$ and $x\ge0$, the other single-round term $1+(1-b)x$ is at most $M$. Expanding the two updates gives
\begin{align*}
G_{r_e}  &=T_a(T_b(x))=\max\{M,\,2-a+(1-a)(1-b)x\},\\
G'_{r_e} &=T_b(T_a(x))=\max\{M,\,2-b+(1-a)(1-b)x\}.
\end{align*}
Thus $G'_{r_e}\le G_{r_e}$. By \cref{claim:permute}, $G'_n\le G_n$, and dividing by $n$ gives the claim.
\end{proof}

In the proof of the next lemma only, $G$ denotes this auxiliary value $H$. Maximizing it suffices for asymptotic optimality, since the success probabilities differ by at most $1/n$. With an unassigned final candidate the two recurrences agree exactly, so an auxiliary maximizer with the unassigned rounds last is also a finite-$n$ maximizer. When all rounds are assigned, the exchanges below also apply directly to the original recurrence: the backward word starts with $A$ after relabeling, so no exchanged pair contains round $1$. For alternation, \cref{obs:parallel-alternating} gives limiting probability $1/4$ on the $2qn$ interviewed candidates, hence $(2qn/n)/4=q/2$ after normalization by $n$.

\begin{lemma}[Optimal assignment]\label{thm:2assignment-nonoverlap}
Fix $0<q\le 1/2$ and write $m=qn$, assumed integral. Among disjoint assignments, two consecutive blocks of $m$ interviews each, followed by any unassigned rounds, are optimal. Placing the unassigned rounds first instead is asymptotically optimal. When each assignment is paired with its optimal policy, the block assignment gives a strictly higher limiting success probability than alternation.
\end{lemma}

\begin{proof}
First, note that unassigned rounds leave the $G$ value unchanged. For any fixed order of the
interviewed candidates, moving the unassigned candidates to the
beginning does not change $G_n$. We may therefore place these candidates first
in the asymptotic analysis.

Read the interviewed rounds backward, and let $m_A,m_B$ count
the rounds assigned to each interviewer so far. Without loss of
generality, $m_A\ge m_B$ throughout: whenever the counts are equal,
we may exchange the remaining labels without changing the signal
vector.

If all $A$-rounds precede all $B$-rounds in backward order,
the assignment already consists of two consecutive blocks.
Otherwise, there is an adjacent pair $BA$. Let $m_A,m_B$ be
the respective counts immediately before this pair. The count
condition at the prefix ending after its $B$-round gives
$m_A\ge m_B+1$, so $m_A>m_B$ and the pair's rates satisfy
\[
f_B=\frac{1}{qn-m_B}<\frac{1}{qn-m_A}=f_A.
\]
By Lemmas~\ref{lem:swap} and~\ref{claim:permute}, exchanging $BA$ for $AB$ weakly increases
$G_n$. After the exchange, every backward prefix still contains at least
as many $A$-rounds as $B$-rounds: the only affected prefix gains
an $A$-round in place of a $B$-round. Repeating
these exchanges moves all $A$-rounds before all $B$-rounds, producing
two consecutive blocks. 

The strict comparison with
alternation follows from the two-block calculation in the proof of
Theorem~\ref{thm:optimalassignment}, which gives
$
q e^{-(1-1/e)}>\frac{q}{2}. \qedhere
$
\end{proof}

\section{Overlapping Interviewer Assignments}\label{sec:overlap}

We now consider the setting in which both interviewers may be
 assigned to the same candidate. 
 Allowing joint interviews has two
important consequences. First, a joint interview produces a stronger
signal in the current round: the candidate is compared against the
\emph{union} of the two interviewers' histories. More importantly, joint interviews make
the optimization problem substantially more complicated because they
also affect the quality of signals in subsequent rounds.

To see the second issue, recall that in the disjoint setting each
interviewer contributes a fixed sequence of false-positive rates,
\[
1,\frac12,\frac13,\ldots.
\]
The $i$-th candidate evaluated by an interviewer has false-positive rate
$1/i$, independently of where that candidate appears in the overall
assignment. Thus, optimizing a disjoint assignment amounts to choosing
a \emph{shuffle} of two fixed sequences, where a shuffle is an
interleaving that preserves the order within each sequence. This is no
longer true with overlapping assignments. A jointly evaluated candidate
enters both interviewers' histories, and surviving a trusted joint
round reveals information about how that candidate compares with both
private histories. Consequently, the conditional quality of a later
solo signal can depend not only on how many candidates each interviewer
has evaluated, but also on when earlier joint interviews occurred and on how the policy responded to their signals. As a result, the two components of a schedule, the
assignment and the stopping policy, no longer decouple: both alter the
conditional quality of future signals, so the overlapping problem cannot
be reduced to selecting a fixed $(\mathbf{f}, \mathbf{k})$ vector via assignment and
applying \cref{sec:opt_policy}. Instead, we optimize directly over
\emph{non-adaptive} schedules, in which both the assignment and each
round's stopping rule are fixed in advance.


\vspace{0.1cm}
\noindent\textbf{Notation.} We write each round of a non-adaptive schedule as a letter with a subscript. The letter gives the assignment for that round: $A$ or $B$ for a solo interview, $J$ for a joint interview, and $N$ for no interviewer. The subscript gives the policy rule: $I$ (\observe) rejects regardless of the signal, and $T$ (\accept) accepts on \high\ and rejects on \low. Thus $J_I$ and $J_T$ have the same assignment but different policy rules. We write $N_I$ for an unassigned round in which the policy rejects, and $F$ for the final round in which the policy accepts without an interview. Exponents count consecutive rounds of the same type. For example, $A_I^3$ denotes three solo interviews by $A$ in which the policy rejects every candidate.

\begin{example}[A joint round changes a subsequent solo signal]\label{ex:overlap}
Consider the prefix
\[
    A_I,\ B_I,\ J_T,
\]
followed by an $A$-only round. Based only on the number of candidates
$A$ has evaluated, the next candidate is the third candidate in $A$'s
history, suggesting the marginal false-positive rate $1/3$. This
calculation, however, ignores what is learned from reaching the next
round. Because $J_T$ is trusted, reaching the next round means that the
joint candidate produced a \low\ signal and hence was not better than
both privately evaluated candidates. This rules out some possible
relative rankings of the preceding candidates. After conditioning on
this information, the probability that the next candidate is better
than both previous candidates seen by $A$ is $3/8$, rather than $1/3$.
The calculation is given after \cref{lem:overlap-survival}.
\end{example}

A joint interview in a trusted round therefore creates a three-way trade-off. It
provides a stronger signal in the current round, changes the conditional
quality of signals available in future rounds, and consumes one unit of
quota from each interviewer. For this reason, the overlapping problem
cannot be reduced to arranging a fixed collection of signal qualities,
as in the disjoint case.

\begin{figure}[h]
\centering
\includegraphics[width =0.8 \textwidth ]{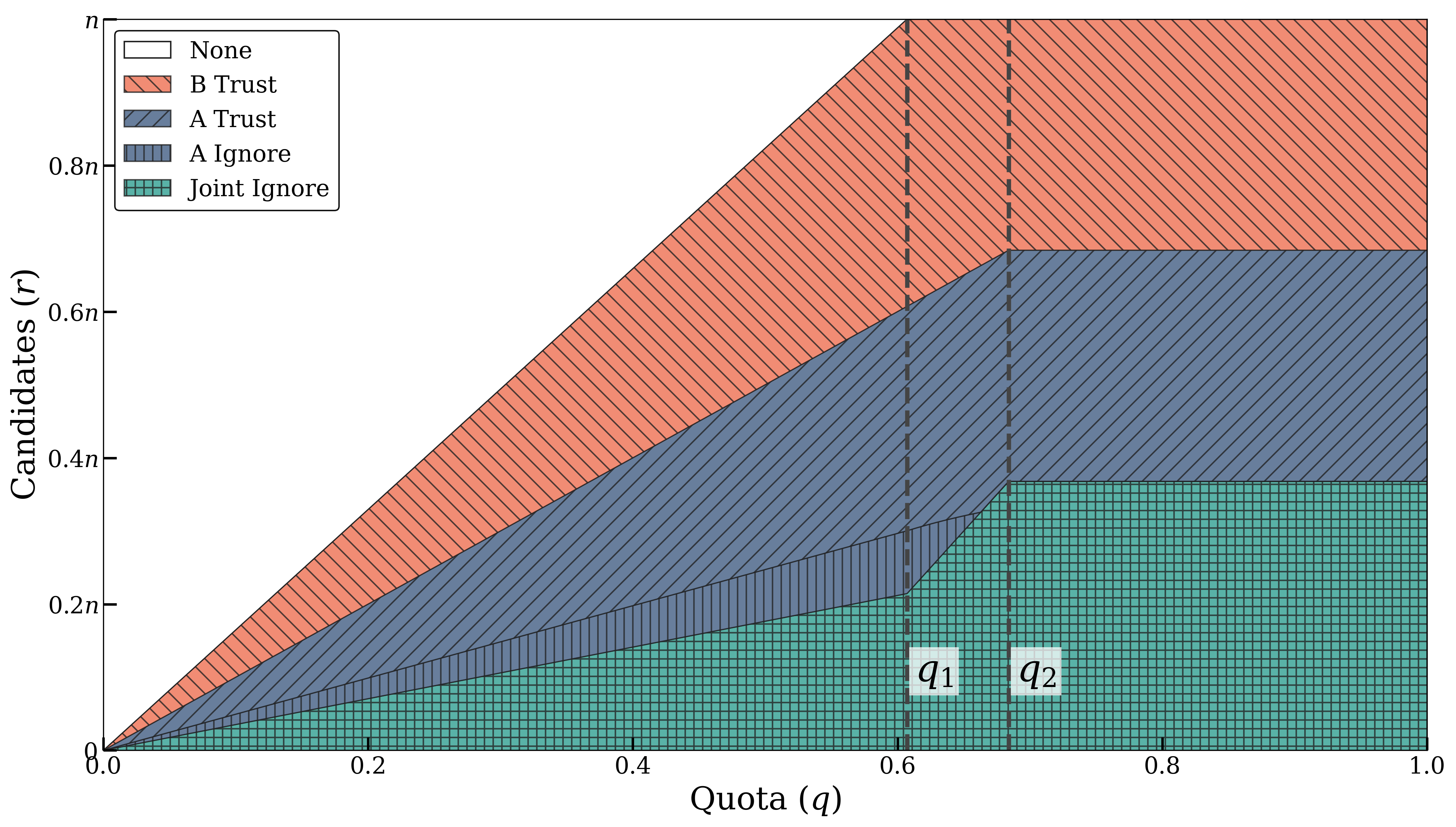}
\caption{
An asymptotically optimal non-adaptive schedule for two overlapping interviewers. The phase labels give the assigned interviewers and the policy rule. The $x$-axis corresponds to the quota parameter $q\in (0, 1]$. The $y$-axis corresponds to the $n$ candidates, ordered bottom-up based on their arrival order. For each $q$ value, the corresponding vertical slice of the chart describes the schedule when each interviewer has quota $qn$. 
\\
To provide some intuition, for $q \leq q_1$, joint interviews consume quota from both interviewers, leaving some rounds unassigned; the phase proportions remain fixed and grow linearly with \(q\) until the unassigned phase disappears at \(q_1\). As quota increases further, joint \observe\ rounds replace solo \observe\ rounds, until the solo-\(A\) \observe\ phase vanishes at \(q\approx0.662804\). At this point, the two solo \accept\ phases become equal. Because both interviewers have observed the entire ignored prefix jointly, assigning the remaining trusted candidates to either interviewer entails no information loss relative to the single-interviewer setting. The joint \observe\ phase reaches \(n/e\) at \(q_2\), after which the schedule attains a success probability \(1/e\) and additional quota has no value.
}
\label{fig:secretary2}
\end{figure}

In this section, we characterize an asymptotically optimal non-adaptive schedule for every quota $q\in(0,1]$. The schedules are illustrated in \cref{fig:secretary2}. First, we show that an optimal non-adaptive schedule can be represented by a small number of contiguous phases. Within this structure, the relevant posterior information depends only on how many rounds of each type have occurred. Second, within
this structured class, we derive a closed-form expression for the
probability of surviving the trusted rounds and, consequently, for the
conditional quality of each subsequent signal. Finally, we optimize the
lengths of the phases subject to the two quota constraints and identify
the optimal assignment and stopping policy in each quota regime. All the missing proofs can be found in \cref{app:overlap}.

\vspace{0.1cm}
\noindent\textbf{Properties of Non-Adaptive Schedules.}~
We begin by ordering the ignored and trusted rounds.

\begin{lemma}[\observe\ before \accept]\label{lem:overlap-observe-first}
For every feasible non-adaptive schedule, there is a weakly better schedule using the same quota in which every \observe\ round precedes every \accept\ round.
\end{lemma}

\begin{proof}
Consider two adjacent actions $X_T,Y_I$, where $X,Y\in\{A,B,J\}$. We compare the two schedules that differ only in the order of these rounds, $X_T,Y_I$ or $Y_I,X_T$, by pairing each arrival order under the first schedule with the arrival order under the second schedule in which the candidates occupying these two positions are exchanged. Thus, the same candidate is assigned to $X_T$ and the same candidate is assigned to $Y_I$ in the two paired executions.

If the target is assigned to $X_T$, its signal is \high\ and both executions select it. If the target is assigned to $Y_I$, both executions reject it and hence both lose. It remains to consider the case in which both candidates are non-targets. Suppose the execution with $X_T,Y_I$ survives the first action. Performing $Y_I$ before $X_T$ can only increase the private maximum of $A$, the private maximum of $B$, or both, depending on $Y$. It cannot turn a \low\ signal at $X_T$ into a \high\ signal. Hence the execution with $Y_I,X_T$ also survives the pair. After the pair, the same two candidates have been added to the same interviewer histories, so the histories in the paired executions are identical. The swapped order may additionally survive realizations on which $X_T,Y_I$ stops at a non-target. It is therefore weakly better.

Repeatedly applying this adjacent exchange moves every \observe\ round before every \accept\ round without changing either quota.
\end{proof}

\begin{lemma}[Joint \accept\ before solo \accept]\label{lem:overlap-joint-first}
Once all \observe\ rounds have been moved to the beginning, there is a weakly better trusted suffix in which every $J_T$ round precedes every $A_T$ and $B_T$ round.
\end{lemma}

\begin{proof}
It is enough to compare an adjacent pair $A_T,J_T$ with $J_T,A_T$; the argument for $B$ is symmetric. Let $M_A$ and $M_B$ be the private maxima immediately before the pair.

If the target occupies the first position, both orders select it. If the target occupies the second position, the first candidate is a non-target. A joint \high\ signal requires this candidate to exceed both $M_A$ and $M_B$, whereas an $A$-only \high\ signal requires it only to exceed $M_A$. Therefore the order $J_T,A_T$ reaches the target whenever $A_T,J_T$ does, and possibly more often.

Now suppose that the target arrives later. Let $x,y$ be the two non-target values assigned to $A_T,J_T$ in the first order, and pair this realization with the realization in which $y,x$ are assigned to $J_T,A_T$ in the second order. If $A_T,J_T$ survives, then $x\le M_A$ and $y\le\max\{M_A,M_B\}$. Consequently, $J_T$ survives when it sees $y$, and the following $A_T$ survives when it sees $x$, because its updated $A$-history maximum is at least $M_A$. After the pair, both executions have the same private maxima,
\[
\max\{M_A,x,y\}\quad\text{and}\quad \max\{M_B,y\}.
\]
Thus every surviving realization of $A_T,J_T$ is paired with a surviving realization of $J_T,A_T$ having exactly the same information for all later rounds. This proves the weak dominance. Repeating the exchange moves all joint trusted rounds before all solo trusted rounds.
\end{proof}

\subsection{Induced Signal Quality}

We next isolate the reason that phase \emph{counts}, rather than their detailed internal order, are sufficient. 

\begin{lemma}[Count sufficiency]\label{lem:overlap-count-sufficiency}
Suppose an \observe\ prefix contains $m$ rounds of $J_I$, $a$ rounds of $A_I$, and $b$ rounds of $B_I$, in an arbitrary order, followed by $c$ rounds of $J_T$ and then by an arbitrary interleaving of $i$ rounds of $A_T$ and $j$ rounds of $B_T$. Conditional on none of these candidates being the target, both
\begin{enumerate}
    \item the event that the policy reaches the end of these actions, and
    \item the conditional distribution of the two private maxima at that point
\end{enumerate}
depend only on the six counts $(m,a,b,c,i,j)$, not on the order within the \observe\ prefix or on the interleaving of the solo trusted rounds.
\end{lemma}

\begin{proof}
Let $\mathcal C_I,\mathcal A_I,\mathcal B_I$ be the sets of values assigned to $J_I,A_I,B_I$, and let $\mathcal C_T,\mathcal A_T,\mathcal B_T$ be the values assigned to $J_T,A_T,B_T$. Write $M(S)$ for the largest value in a set $S$, with $M(\varnothing)=-\infty$.

The policy rejects every candidate in the \observe\ prefix. Therefore, after that prefix, the two private maxima are
\[
M(\mathcal C_I\cup\mathcal A_I)
\quad\text{and}\quad
M(\mathcal C_I\cup\mathcal B_I),
\]
regardless of the order in which the ignored candidates arrived.

During the joint trusted block, a candidate is \high\ exactly when it is a new record relative to the union of the two histories. Hence all $c$ joint trusted rounds are survived exactly on the event
\[
E_J=\left\{M(\mathcal C_T)<
M(\mathcal C_I\cup\mathcal A_I\cup\mathcal B_I)\right\}.
\]
On $E_J$, the private maxima immediately before the solo trusted rounds are
\[
M(\mathcal C_I\cup\mathcal A_I\cup\mathcal C_T)
\quad\text{and}\quad
M(\mathcal C_I\cup\mathcal B_I\cup\mathcal C_T).
\]
An $A_T$ candidate that produces a \low\ signal does not change the first of these maxima. It follows that all $i$ actions $A_T$ are survived exactly when
\[
E_A=\left\{M(\mathcal A_T)<
M(\mathcal C_I\cup\mathcal A_I\cup\mathcal C_T)\right\}.
\]
Similarly, all $j$ actions $B_T$ are survived exactly when
\[
E_B=\left\{M(\mathcal B_T)<
M(\mathcal C_I\cup\mathcal B_I\cup\mathcal C_T)\right\}.
\]
Thus survival is the event $E_J\cap E_A\cap E_B$. This description refers only to the six sets and not to the order of their elements. Moreover, on this event the private maxima remain the two maxima displayed above. Since the non-target values are exchangeable, the joint distribution of these sets and maxima depends only on their cardinalities $(m,a,b,c,i,j)$. This proves both claims.
\end{proof}

Count sufficiency identifies the state variables but does not yet provide their probabilities. The following lemma computes them by locating the largest evaluated non-target.

\begin{lemma}[Survival probability]\label{lem:overlap-survival}
Under the conditions of \cref{lem:overlap-count-sufficiency}, let $p_c(i,j)$ be the probability of surviving all $c+i+j$ trusted rounds, conditional on all $N=m+a+b+c+i+j$ evaluated candidates being non-targets. Then, for $N>0$,
\begin{equation}\label{eq:overlap-survival}
p_c(i,j)=\frac{1}{N}
\left[
m+a\frac{m+b+c}{m+b+c+j}
+b\frac{m+a+c}{m+a+c+i}
\right],
\qquad N=m+a+b+c+i+j,
\end{equation}
Here we set $p_0(0,0)=1$ when $N=0$.
\end{lemma}

\begin{proof}
By \cref{lem:overlap-count-sufficiency}, we may ignore the internal order and partition on the location of the largest of the $N$ evaluated non-target values.

If the largest value lies in $\mathcal C_I$, which occurs with probability $m/N$, it belongs to both private histories and every trusted candidate is below it. Survival is then automatic.

If the largest value lies in $\mathcal A_I$, which occurs with probability $a/N$, the joint trusted block and every $A_T$ round are automatically survived. The only remaining requirement is that no $B_T$ candidate exceed the largest value in $B$'s history before the $B_T$ rounds. Among the $m+b+c+j$ values in
\[
\mathcal C_I\cup\mathcal B_I\cup\mathcal C_T\cup\mathcal B_T,
\]
the largest must lie in the first three sets, whose total size is $m+b+c$. By exchangeability, this has probability $(m+b+c)/(m+b+c+j)$.

The case in which the largest value lies in $\mathcal B_I$ is symmetric and contributes
\[
\frac{b}{N}\frac{m+a+c}{m+a+c+i}.
\]
If the largest evaluated value lies in any trusted set, its first appearance in the corresponding trusted block produces a \high\ signal at a non-target and the policy stops. The three surviving cases are disjoint and exhaustive, and adding their probabilities gives \eqref{eq:overlap-survival}.
\end{proof}

The example in the opening paragraph is now immediate. Conditional on surviving the prefix $A_I,B_I,J_T$, we have
\[
p_1(0,0)=\frac{2}{3},
\qquad
p_1(1,0)=\frac{5}{12}.
\]
Consequently, conditional on reaching the next $A_T$ round, its false-positive probability is
\[
1-\frac{p_1(1,0)}{p_1(0,0)}
=1-\frac{5/12}{2/3}=\frac{3}{8}.
\]

\subsection{Structure of an Optimal Schedule}

\begin{lemma}[The solo trusted rounds form two blocks]\label{lem:overlap-solo-blocks}
Fix $m,a,b,c$ and fixed numbers $u,v$ of solo trusted rounds. Among all interleavings of the $u$ actions $A_T$ and the $v$ actions $B_T$, there is an optimal order consisting of one $A_T$ block and one $B_T$ block. Thus the order is either $A_T^uB_T^v$ or $B_T^vA_T^u$.
\end{lemma}

\begin{proof}
If either interviewer enters the solo suffix with an empty history, their first trusted interview accepts unconditionally. If they have any trusted rounds, only the number of rounds of the other interviewer before this first acceptance opportunity matters. Inserting one more of the other interviewer's rounds immediately before it preserves success when the target occupies the old position (both rules accept the target) and can also select the target in the next position. Thus we may put all rounds of the other interviewer first. If either solo block has length zero, the claim is immediate. We may now assume $m+a+c>0$ and $m+b+c>0$.

Consider an adjacent pair following $i$ actions $A_T$ and $j$ actions $B_T$. Both orders have the same success probability if the target occupies the first position. If it occupies the second position, the probabilities of reaching it are $p_c(i+1,j)$ for $A_T,B_T$ and $p_c(i,j+1)$ for $B_T,A_T$. For any later target position the two orders contribute equally by \cref{lem:overlap-count-sufficiency}. Hence
\[
A_T,B_T\ \text{is weakly preferred to}\ B_T,A_T
\quad\Longleftrightarrow\quad
p_c(i+1,j)\ge p_c(i,j+1),
\]
where the comparison uses the survival probabilities from the start of the schedule.

Substituting \eqref{eq:overlap-survival} gives
\begin{align}\label{eq:overlap-solo-exchange}
p_c(i+1,j)-p_c(i,j+1)
=\frac{1}{N+1}\Bigg[
&\frac{a(m+b+c)}{(m+b+c+j)(m+b+c+j+1)}\nonumber\\
-&\frac{b(m+a+c)}{(m+a+c+i)(m+a+c+i+1)}
\Bigg].
\end{align}
The sign of the bracket is weakly increasing in $i$ and weakly decreasing in $j$. Thus using $A_T$ makes $A_T$ weakly more attractive at the next comparison, whereas using $B_T$ makes $B_T$ weakly more attractive. This is a self-reinforcing adjacent-interchange rule.

Fix a run of $s$ actions $B_T$ lying between two nonempty runs of $A_T$, and let $R$ be the total number of $A_T$ actions in these two runs. For $0\le r\le R$, let $W(r)$ be the unnormalized value contributed by ordering this portion as
$
A_T^rB_T^sA_T^{R-r},
$
with the remainder of the schedule fixed. Moving the first $A_T$ action after the $B_T$ run to its left gives
\[
W(r+1)-W(r)
=\sum_{h=0}^{s-1}
\left[p_c(i+r+1,j+h)-p_c(i+r,j+h+1)\right]
\]
for the counts $(i,j)$ at the beginning of this portion. Put $x=m+a+c+i+r$, $L=m+b+c$, and $D=b(m+a+c)$. For each $h$, let
\[
    C_h=\frac{aL}{(L+j+h)(L+j+h+1)},\qquad d_h=b+j+h+1.
\]
By \eqref{eq:overlap-solo-exchange}, multiplying the difference by $x(x+1)>0$ gives
\[
    x(x+1)\bigl(W(r+1)-W(r)\bigr)
    =\sum_{h=0}^{s-1}\left[C_h(x+1)\frac{x}{x+d_h}-\frac{D}{x+d_h}\right].
\]
Here $C_h,D\ge0$ and $d_h>0$ are independent of $r$. Both $x+1$ and $x/(x+d_h)$ increase with $x$, and $-D/(x+d_h)$ is nondecreasing. Thus the scaled difference is nondecreasing in $r$. Since the scaling factor is positive, once $W(r+1)-W(r)$ is nonnegative it remains so. Hence $W(r)$ is maximized at $r=0$ or $r=R$. The intervening $B_T$ run can therefore be moved to one end without decreasing the value, reducing the number of transitions. The symmetric argument applies to an $A_T$ run lying between two $B_T$ runs. Iterating proves that an optimal word has at most one transition, namely $A_T^uB_T^v$ or $B_T^vA_T^u$.
\end{proof}

We can now state the structure theorem without using any posterior formula before its order-independence has been established.

\begin{lemma}[Structure of an Optimal Schedule]\label{thm:overlap_structure}
For two overlapping interviewers with $qn$ quota and any $q\in(0,1]$, there exists an optimal non-adaptive schedule with the following sequence of phases, where any phase may have length zero and the labels $A$ and $B$ may be exchanged:
\[
N_I\ \longrightarrow\ J_I\ \longrightarrow\ A_I\ \longrightarrow\ B_I
\ \longrightarrow\ J_T\ \longrightarrow\ A_T\ \longrightarrow\ B_T\ \longrightarrow\ F.
\]
The $N_I$ rounds may be placed anywhere without changing the value, and the relative order of the $J_I,A_I,B_I$ rounds is immaterial; the displayed order is a convenient representative.
\end{lemma}

\begin{proof}
\cref{lem:overlap-observe-first} moves every ignored action before every trusted action. \cref{lem:overlap-joint-first} moves every $J_T$ action before the solo trusted actions, and \cref{lem:overlap-solo-blocks} arranges the latter into two blocks. \cref{lem:overlap-count-sufficiency} shows that the order of $J_I,A_I,B_I$ within the ignored prefix has no effect, so we choose the displayed representative. The labels $A$ and $B$ may be exchanged by symmetry.

An $N_I$ round neither changes an interviewer history nor creates a stopping event. Removing such rounds leaves the same ordered sequence of evaluated actions, so exchangeability implies that their placement is immaterial. Finally, if no earlier candidate has been selected, accepting the final candidate weakly dominates rejecting it. This gives the final action $F$ and completes the proof.
\end{proof}

\subsection{The Optimal Non-Adaptive Schedule}
By the structure lemma, optimizing over non-adaptive schedules reduces to choosing the (at most) six phase lengths. Let $m,a,b,c,u,v$ denote the lengths of $J_I,A_I,B_I,J_T,A_T,B_T$, respectively.

\begin{lemma}[Value of a normal-form schedule]\label{lem:overlap-policy-value}
For finite $n$, the exact success probability of the normal-form schedule is
\begin{equation}\label{eq:finite-overlap-value}
V_n(m,a,b,c,u,v)=\frac{1}{n}\left[
\sum_{z=0}^{c-1}p_z(0,0)
+\sum_{i=0}^{u-1}p_c(i,0)
+\sum_{j=0}^{v-1}p_c(u,j)
+p_c(u,v)
\right].
\end{equation}
The maximization is over nonnegative integer lengths satisfying
\[
m+a+c+u\le qn,\qquad
m+b+c+v\le qn,\qquad
m+a+b+c+u+v\le n-1.
\]

In the asymptotic regime, interpret all phase lengths as fractions of $n$, let $H=m+a+b$, and use \(\eqref{eq:overlap-survival}\) for the normalized phase lengths, taking the survival factor of an empty trusted block to be one. In particular, a factor \(x/(x+y)\) equals one when \(x=y=0\), and survival from an entirely empty prefix is one. Then
\begin{equation}\label{eq:asymptotic-overlap-value}
V(q)=\max\left\{
\int_0^c\frac{H}{H+z}\,dz
+\int_0^u p_c(s,0)\,ds
+\int_0^v p_c(u,t)\,dt
\right\},
\end{equation}
where the maximum is subject to
\[
m+a+c+u\le q,\qquad
m+b+c+v\le q,\qquad
m+a+b+c+u+v\le1.
\]
\end{lemma}

\begin{proof}
The target is uniformly distributed among the $n$ positions. If it arrives in a trusted round, it produces a \high\ signal because the signals have no false negatives. The policy selects it exactly when every preceding trusted non-target produced a \low\ signal.

Before the $(z+1)$-st $J_T$ round, this survival probability is $p_z(0,0)$. Before the $(i+1)$-st $A_T$ round it is $p_c(i,0)$, and before the $(j+1)$-st $B_T$ round it is $p_c(u,j)$. If every trusted round is survived, the final blind-acceptance action is reached with probability $p_c(u,v)$. Multiplying each contribution by the target-position probability $1/n$ and summing proves \eqref{eq:finite-overlap-value}.

Let \(\Phi(\mathbf{x})\) denote the sum of the three integrals at
normalized phase lengths \(\mathbf{x}\). For any feasible vector
\(\mathbf{k}\) of integer phase lengths, the three normalized sums in
the finite formula are left Riemann sums for \(\Phi(\mathbf{k}/n)\).
Within each trusted block, survival probability lies in \([0,1]\) and
is nonincreasing as more rounds are added. Each left sum therefore
exceeds its integral by at most \(1/n\). The final blind acceptance
contributes at most another \(1/n\), so
\[
    0 \le V_n(\mathbf{k}) - \Phi(\mathbf{k}/n) \le \frac{4}{n}.
\]
This bound is uniform over all feasible schedules. In particular, the
finite optimum is at most \(\sup_{\mathbf{x}} \Phi(\mathbf{x}) + 4/n\).

Conversely, fix any feasible \(\mathbf{x}\) and round each phase length
down to obtain \(\mathbf{k}_n = \lfloor (n-1)\mathbf{x} \rfloor\).
This respects both quotas, reserves the final round, and keeps every
zero-length phase exactly zero. Within each positive-length block the
survival integrands converge at every interior point and are bounded
by one. Hence \(\Phi(\mathbf{k}_n/n) \to \Phi(\mathbf{x})\), giving the
matching lower bound. Finally, the empty-block convention makes each
survival factor upper semicontinuous: at a vanishing denominator its
assigned value is one. The bounded survival integrals are therefore
upper semicontinuous as well, so the supremum is attained on the
compact feasible set.

After division by $n$, the three sums converge to the three integrals in \eqref{eq:asymptotic-overlap-value}; the final blind-acceptance term is $O(1/n)$ and vanishes. The constraints are the two interviewer quotas and the length of the candidate sequence.
\end{proof}

For $q\le(1+e^{-1})/2$, \cref{lem:bc-zero} shows that some global maximizer has $b=c=0$. Thus an optimal schedule can omit both the solo $B_I$ phase and the joint $J_T$ phase. The proof of \cref{thm:optimaljoint} then optimizes the remaining lengths on this face.

\begin{theorem}[Optimal Non-Adaptive Schedule]\label{thm:optimaljoint}
For two overlapping interviewers with $qn$ quota, an asymptotically optimal non-adaptive schedule takes one of three forms, depending on the value of $q\in (0, 1]$. 

\paragraph{Regime 1}: $0<q\le q_1=\frac{1}{2-\mu}\approx0.607212$. Let $(\mu,\alpha)$ denote the unique maximizer of the two-variable objective \eqref{eq:overlap-scale-objective}, with $\mu\approx0.3531286$ and $\alpha\approx0.1414268$. An optimal schedule in this regime is
\[
N_I^{[1-(2-\mu)q]n}
\ \longrightarrow\ J_I^{\mu qn}
\ \longrightarrow\ A_I^{\alpha qn}
\ \longrightarrow\ A_T^{(1-\mu-\alpha)qn}
\ \longrightarrow\ B_T^{(1-\mu)qn}.
\]
The success rate scales linearly with the quota:
\[
V(q)=q\psi(\mu,\alpha)\approx0.5662311q.
\]

\paragraph{Regime 2}: $q_1<q<q_2=\frac{1+e^{-1}}{2}\approx0.683940$. Define
\begin{equation}\label{eq:overlap-regime-two-a}
\Gamma(q)=\left[
q\exp\!\left(
-1+\frac{2q-1}{1-q}\ln\frac{q^2}{2q-1}
\right)-(2q-1)
\right]_+,
\end{equation}
where $[x]_+=\max\{x,0\}$. Here, $\Gamma(q)$ is the length of the $A_I$ phase as a fraction of $n$. An optimal schedule in this regime is
\[
J_I^{(2q-1)n}
\ \longrightarrow\ A_I^{\Gamma(q)n}
\ \longrightarrow\ A_T^{[1-q-\Gamma(q)]n}
\ \longrightarrow\ B_T^{(1-q)n}.
\]

The success probability is
\[
V(q)
=
\bigl(2q-1+\Gamma(q)\bigr)
\ln\frac{q}{2q-1+\Gamma(q)}
+
(2q-1)\ln\frac{1}{q}
+
\frac{(2q-1)\Gamma(q)}{1-q}
\ln\frac{q^2}{2q-1}.
\]

\paragraph{Regime 3}: $q_2\le q\le1$.
The optimal value reaches the classical secretary upper bound under full
relative-rank information. Throughout this regime, an optimal schedule is
\[
J_I^{n/e}
\ \longrightarrow\
A_T^{(1-e^{-1})n/2}
\ \longrightarrow\
B_T^{(1-e^{-1})n/2},
\qquad
V(q)=\frac1e.
\]

\end{theorem}

\begin{figure}[h]
    \centering
    \includegraphics[width = 0.48 \textwidth]{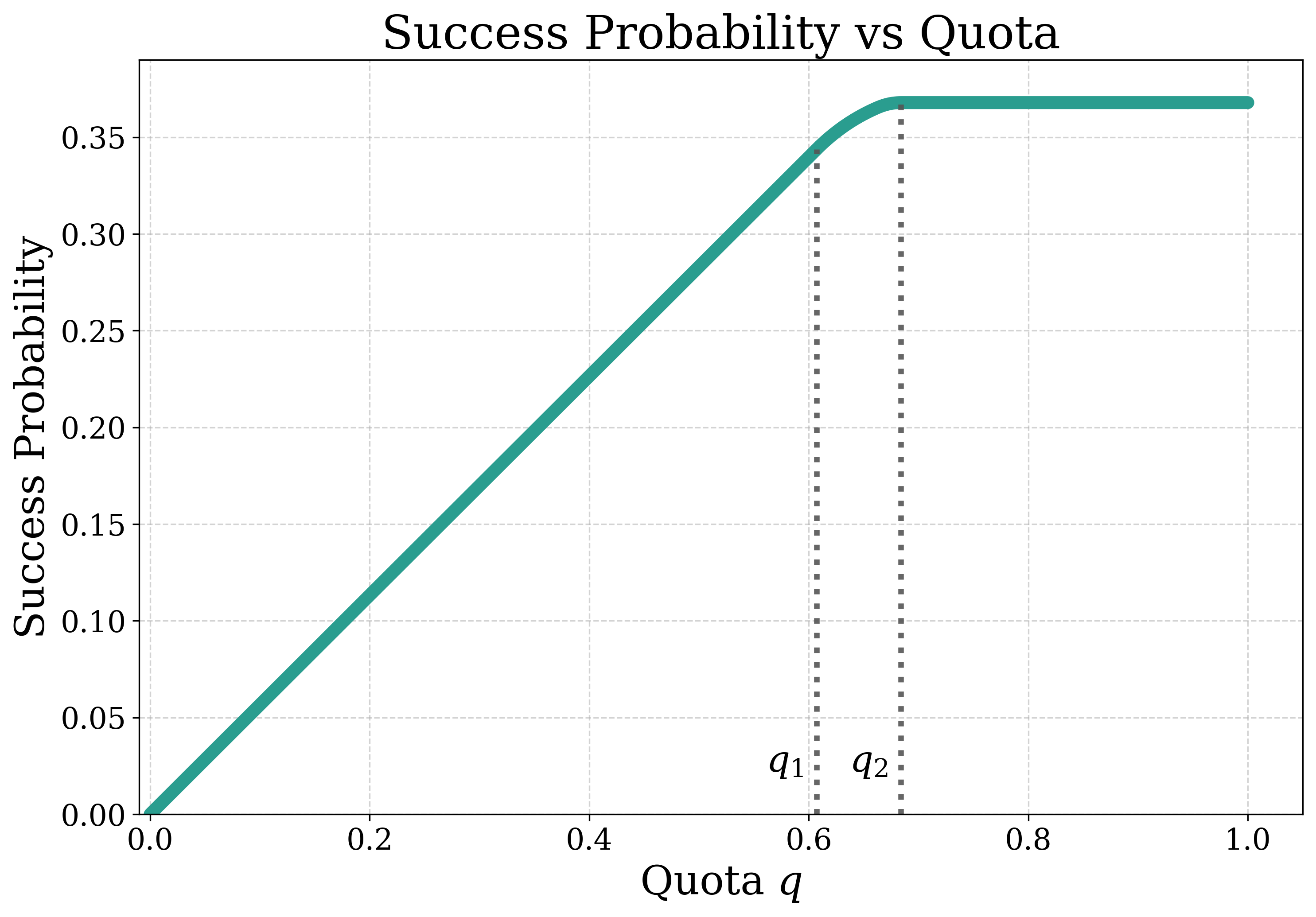}
    \includegraphics[width = 0.48 \textwidth]{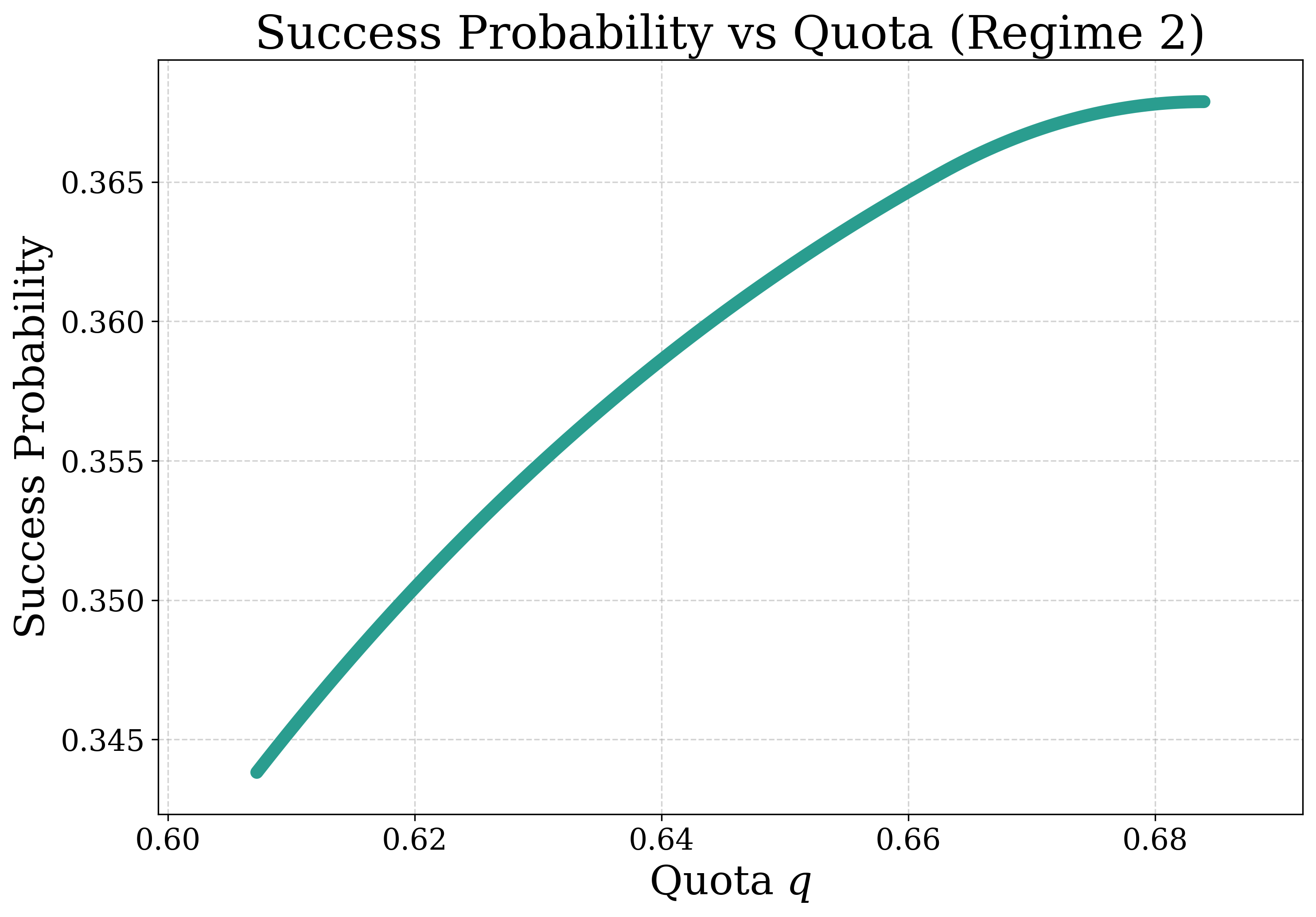}
    \caption{The asymptotic success probability of the optimal non-adaptive schedule for each quota $q$, with $q_1$ and $q_2$ corresponding to the thresholds of regime changes. The plot on the right focuses on the range of $q$ values corresponding to regime 2, which is the non-linear portion. }
    \label{fig:optimal_trade-off}
\end{figure}

We begin by reducing \eqref{eq:asymptotic-overlap-value} to a finite-dimensional objective. An optimal representative may be chosen to exhaust both interviewer quotas. If the value is below the classical secretary upper bound under full relative-rank information. and a positive amount of quota is unused, then either an $N_I$ interval can be changed into a solo \observe\ interval or the unused interviewer can be added to an existing interval; this weakly strengthens subsequent signals and creates no false negative. In the upper-bound regime, the quota-tight representative stated in the theorem has the same value\footnote{in Regime~3, the theorem displays the equivalent, simpler representative that leaves excess quota unused.}.Hence
\[
u=q-m-a-c,\qquad v=q-m-b-c.
\]
The total length of the six evaluated phases is then $2q-m-c$, so the time constraint is equivalent to
\[
m+c\ge\max\{0,2q-1\}.
\]

For compactness, define
\[
H=m+a+b,\qquad K=m+a+c,\qquad L=m+b+c,
\qquad T=2q-m-c.
\]
The contribution of the joint trusted block is
\[
\int_0^c\frac{H}{H+z}\,dz=H\ln\frac{H+c}{H}.
\]
Substitution of \eqref{eq:overlap-survival} into the first solo integral gives
\[
\int_0^u p_c(s,0)\,ds
=K\ln\frac{q}{K}-c\ln\frac{q+b}{K+b},
\]
and the second solo integral gives
\[
\int_0^v p_c(u,t)\,dt
=\left(m+\frac{bK}{q}\right)\ln\frac{T}{q+b}
+\frac{aL}{q-m-c}
\left(\ln\frac{q}{L}-\ln\frac{T}{q+b}\right).
\]
Therefore the exact compact objective is
\begin{align}\label{eq:overlap-closed-objective}
\Phi_q(m,a,b,c)={}&H\ln\frac{H+c}{H}
+K\ln\frac{q}{K}
-c\ln\frac{q+b}{K+b}\nonumber\\
&+\left(m+\frac{bK}{q}\right)\ln\frac{T}{q+b}
+\frac{aL}{q-m-c}
\left(\ln\frac{q}{L}-\ln\frac{T}{q+b}\right),
\end{align}
with boundary values defined by continuity, over
\[
m,a,b,c\ge0,\quad m+a+c\le q,\quad m+b+c\le q,
\quad m+c\ge\max\{0,2q-1\}.
\]

\begin{lemma}\label{lem:bc-zero}
For $0<q\le q_2=(1+e^{-1})/2$, the program \eqref{eq:overlap-closed-objective} has a global maximizer with $b=c=0$.
\end{lemma}

\begin{proof}
Divide all lengths by $q$ and use $m,a,b,c$ for the normalized lengths. Write $\Phi$ for the objective divided by $q$. Put $s=m+c$, $d=1-s$, $T=2-s$, $\delta=\max\{0,2-1/q\}$, and $s_0=2/(e+1)$. The constraints become
\[
\delta\le s\le1,\qquad 0\le m\le s,\qquad 0\le a,b\le d.
\]
The assumed range of $q$ gives $\delta\le s_0$. All expressions below use continuous boundary values. Put $H=m+a+b$, $U=s+a+b$, $K=s+a$, $L=s+b$, $u=d-a$, and $v=d-b$. Integrating the two terms on the right gives the decomposition of \eqref{eq:overlap-closed-objective}
\begin{align}
 \Phi(m,a,b,s-m)&=H\log(T/H)+E_s(a,b),\label{eq:bc-decomposition}\\
 -E_s(a,b)&=b\int_0^u\frac{i}{(K+i)(U+i)}\,di
       +\int_0^v\frac{at/(L+t)+bu}{1+b+t}\,dt\ge0.\notag
\end{align}
Thus $\Phi\le T/e$. For $s\ge s_0$ this is at most $s_0$, the value of the feasible point $(s_0,0,0,0)$. It suffices to treat $s\le s_0$.

\smallskip\noindent\textit{Boundary reductions.}
On $c=0$, fix $x=m+a$, $y=m+b$. Differentiating along this face gives
\[
 \frac{d}{dm}\Phi(m,x-m,y-m,0)
 =\int_0^{1-y}\frac{j(1-x)(1+1/(y+j))}{(1+y-m+j)^2}\,dj\ge0.
\]
Increase $m$ until $a=0$, $b=0$, or $s=s_0$. Feasibility is preserved since $x,y\le1$.

On $a=0$, fix $m,c$ and set $D(b)=\Phi(m,b,0,c)-\Phi(m,0,b,c)$. We have $D(0)=D(d)=0$ and $D''(b)=-1/(s+b)+s/(1+b)<0$ for $0<b<d$. Hence $D\ge0$ and we can pass to $b=0$. There
\[
 \Phi=H\log(T/H)-aJ(s),\qquad H=m+a,\qquad
 J(s)=\frac{\log(2-s)+s\log s}{1-s}>0.
\]
Indeed the numerator $j$ has $j(1)=j'(1)=0$ and $j''(s)=1/s-1/(2-s)^2>0$ for $0<s<1$. At fixed $s,H$, reduce $a$ to $\max\{0,H-s\}$. If $H\ge s$ this gives $c=0$ with $b=0$. Otherwise $a=0$, and increasing $m=H$ to $s$ weakly improves the value because $s\le T/e$. This also gives $b=c=0$.

On $u=0$ (that is, $a=d$), \eqref{eq:bc-decomposition} gives
\[
 \Phi=H\log(T/H)-R_s(b),\qquad
 R_s(b)=(1+b)\log\frac{T}{1+b}+(s+b)\log(s+b).
\]
Since $T(s+b)-(1+b)=d(b-d)\le0$, we have $R_s'(b)=\log(T(s+b)/(1+b))\le0$. Increase $b$ and decrease $m$ equally until $m=0$ or $b=d$. In the latter case $R_s(d)=0$ and $H=m+2d\ge2d>T/e$ for $s\le s_0$, so decreasing $m$ to zero weakly improves the value. On $v=0$, the integral formula gives the same expression with $R_s(a)$ in place of $R_s(b)$, and the same argument applies.

\smallskip\noindent\textit{Interior points at fixed $s$.}
Suppose a maximizer has $0<m<s$ and $0<a,b<d$. Differentiating \eqref{eq:bc-decomposition} in $m$ gives $H=T/e$, so $a+b<T/e$. Small variations in $a,b$ at fixed $s,H$, with $m=H-a-b$ and $c=s-m$, remain feasible. Thus $E_s$ would have a local maximum. Its second derivatives are
\begin{align*}
 E_{aa}&=-\frac b{KU},\qquad
 E_{bb}=\frac1U-\frac K{1+b}-\frac a{(1+b)L},\\
 E_{ab}&=\frac1U-1-\frac{\log L+s\log(T/(1+b))}{d}.
\end{align*}
Since $L\le1$,
\[
 -\frac{\log L+s\log(T/(L+d))}{d}
 =\int_L^1\frac{1+t}{t(t+d)}\,dt\ge\frac{2(1-L)}T.
\]
Consequently $E_{ab}\ge\ell:=1/U-(s+2b)/T$. Work on the larger region
\[
 \mathcal R=\{(s,a,b):0\le s\le27/50,\ a,b\ge0,\ a+b\le3T/8\},
\]
which contains the points in question since $s_0<27/50$ and $1/e<3/8$.
At fixed $s,a+b$, $E_{bb}$ increases with $b$. At $a=b=t$ its numerator over $U(1+t)(s+t)$ is
\[
 N(s,t)=(s+t)-(s+t)^2(s+2t)-t^2.
\]
For $0<s\le27/50$ this is positive throughout $0\le t\le3(2-s)/16$: it is concave in $t$, $N(s,0)=s-s^3>0$, and $N(s,3(2-s)/16)$ is concave in $s$ with endpoint values $33/256$ and $956433/51200000$. Thus $E_{bb}\le0$ implies $a>b$, hence $s+2b<U$. Also $U\le3/4+5s/8$ and $T-(3/4+5s/8)^2\ge71/256$, so in this case $\ell>1/U-U/T>0$.

Let
\[
 P=K(1+b)L\bigl(T-U(s+2b)\bigr)^2
 +bT^2\bigl[L(1+b)(1+U)-U^2(1+L)\bigr].
\]
The exact polynomial check in \cref{app:overlap-verification} gives $P\ge s^2/16$ throughout $\mathcal R$. If $E_{bb}>0$, then $E_{aa}<0$ gives $\det\nabla^2 E_s<0$. Otherwise $E_{ab}\ge\ell>0$ and direct substitution yields
\[
 \det\nabla^2 E_s\le E_{aa}E_{bb}-\ell^2
 =-\frac{P}{KU^2T^2(1+b)L}<0.
\]
In both cases the Hessian excludes a local maximum. This argument holds at fixed $s$, including $s=\delta$ whenever $0<m<s$.

\smallskip\noindent\textit{The face $m=0$.}
Put $F_0(s,a,b)=\Phi(0,a,b,s)$. For $0\le a,b\le1-s$, the interval checks in \cref{app:overlap-verification} give
\[
 \begin{aligned}
 F_0(s,a,b)&<9/16 &&(0\le s\le2/5),\\
 F_0(s,a,b)&<s\log((2-s)/s) &&(2/5\le s\le27/50).
 \end{aligned}
\]
If $s\le2/5$, the point $(2/5,1/10,0,0)$ is feasible since $\delta\le s$. Its value is
\[
 \tfrac12\log 2+\tfrac25\log(8/5)+\tfrac1{15}\log(25/16)>9/16,
\]
as follows from $\log x\ge2(t+t^3/3)$ with $t=(x-1)/(x+1)$ for $x\ge1$. If $2/5\le s\le s_0$, the feasible point $(s,0,0,0)$ has value $s\log((2-s)/s)$. Thus the face $m=0$ is dominated in the remaining range. The objective is continuous on a compact feasible set, and the preceding cases show that some global maximizer has $b=c=0$.
\end{proof}

\section{Dealing with Multiple Independent Signals in the Same Round}\label{sec:more_signals}

We now extend the single-signal framework established in  \cref{sec:opt_policy} to accommodate multiple independent signals: at each round, the decision-maker receives signals from a set of experts $E$. Let $\sigma^e_r \in \{\high^e, \low^e\}$ 
be the signal provided by expert $e$ at round $r$. We assume the experts are conditionally independent: their errors arise from independent noise sources. Specifically, let $\mathcal{H}_r$ be the full history of earlier vote profiles. Conditional on any $(\mathcal{H}_r=\eta,r^*=s)$ of positive probability with $s\le r$, the votes at round $r$ are mutually independent. Expert $e$ gives a positive vote with probability $1-k_r^e$ if $s=r$ and $f_r^e$ if $s<r$. Note that this is different than the two-interviewer case from \cref{sec:two_interviewers}, where even if both interviewers were assigned to the same round, the result was a single binary signal (\high\ iff the candidate was best-so-far for both of them).

Let $\mathbf{f}^e$ and $\mathbf{k}^e$ denote the false positive and false negative signal quality vectors for expert $e$. The decision-maker observes the full profile of votes $S \subseteq E$, where $S = \{e \in E : \sigma^e_r = \high\}$ represents the set of experts recommending the candidate. Because the signals are conditionally independent, the probability of observing a specific consensus set $S$ decomposes into a product of individual probabilities. All the proofs missing from this Section can be found in \cref{app:withprediction}.

\begin{theorem}\label{thm:multiplesignal}
Let \( E \) denote a set of experts, and let \( \mathcal{P}(E) \) represent the power set of \( E \). Let \( \mathbf{f}^e \) and \( \mathbf{k}^e \) denote the quality vectors of expert \( e \). %
We have $G_1=1$ by accepting the last candidate if reached. The generalization of the recurrence relation from \cref{thm:backwardinduction} for $r\ge2$ is:
\[
G_r = \sum_{S \in \mathcal{P}(E)} \max \left\{ 
\prod_{e \in S} (1 - k^e_r) \prod_{e \notin S} k^e_r, \quad
\prod_{e \in S} f^e_r \prod_{e \notin S} (1 - f^e_r) \cdot G_{r-1} 
\right\}.
\]
\end{theorem}
This theorem generalizes our single-signal framework by allowing the algorithm to optimize its decision for every possible combination of expert opinions (e.g., "Accept if Expert A says \high\ and Expert B says \low"). 

\subsection{The Optimal Policy for Secretary with Dynamic External Predictions.}

To demonstrate the benefits of this generalization, we consider another natural extension of the classic secretary problem where we have access to two distinct signals for each candidate: the standard best-so-far signal and an independent external prediction (e.g., an ML classifier). \citet{DLLV24} recently studied this ``secretaries with advice'' model for the special case where the quality of the external prediction is static over time. The parameters they used were the true positive rate $p$ (probability the prediction returns $\high^\text{pred}$ when the candidate is the target) and the false positive rate $q$ (probability the prediction returns $\high^\text{pred}$ when the candidate is not the target). %

Rather than assuming that the external prediction quality is static, we assume it can vary arbitrarily over time, giving rise to potentially distinct true positive rates $p_r$ and false positive rates $q_r$ for each round $r$.
Mapping these parameters $p_r$ and $q_r$ to our signal quality vectors yields:
\[ \mathbf{k}^{\text{pred}} = \{ 1-p_r \}_{r=1}^n, \quad \mathbf{f}^{\text{pred}} = \{ q_r \}_{r=2}^n. \]

Since the best-so-far signal has zero false negatives, before the last round the optimal policy only considers selecting a candidate when the best-so-far (bsf) signal is $\high^\text{bsf}$. The problem reduces to which prediction signals, if any, lead to acceptance of a best-so-far candidate.

Applying \cref{thm:multiplesignal} yields the following recurrence:
\begin{corollary}[Optimal Policy for Dynamic Predictions]\label{cor:time_varying_opt} For any known dynamic quality profile $\{p_r, q_r\}_{r=1}^n$, the optimal value $G_r$ satisfies $G_1=1$ and, for $r\ge2$,$$G_r = \max \left\{ p_r, ~ \frac{q_r}{ n-r+1} G_{r-1} \right\}
+ \max \left\{ 1-p_r, ~ \frac{1-q_r}{ n-r+1} G_{r-1} \right\}
+ \left( 1 - \frac{1}{ n-r+1} \right) G_{r-1}.$$
The optimal policy at round $r\ge2$ is determined by the binding term in the max operators (choosing acceptance on ties):
\begin{itemize}
\item \textbf{Positive Prediction:} The policy chooses to \select\ given both $\high^\text{bsf}$ and \high\textsuperscript{pred} if and only if 
$$p_r \ge \frac{q_r}{ n-r+1} G_{r-1}.$$
\item \textbf{Negative Prediction:} The policy chooses to \select\ given both $\high^\text{bsf}$ and \low\textsuperscript{pred} if and only if %
$$1-p_r \ge \frac{1-q_r}{ n-r+1} G_{r-1}.$$
\end{itemize}
\end{corollary}

The linear recurrence of \cref{cor:time_varying_opt} for computing the $G_r$ values, combined with the simple conditions above, allow us to very quickly identify the optimal policy for any given time-varying prediction.
The static binary-advice model of \citet{DLLV24} is obtained by taking
the prediction quality to be constant across rounds. The following
corollary makes this connection explicit.
This is a significant simplification from the factor-revealing LP approach used in \cite{DLLV24} to derive the optimal policy.

\begin{corollary}[Recovery of the static-prediction result of \cite{DLLV24}]
\label{cor:static_prediction}
Suppose that the prediction quality is static:
$
p_r=p$ at every round, and
$q_r=q$ for every $r\ge2$
where
$
\Pr(\high^{\mathrm{pred}}\mid\text{target})=p$,
and $
\Pr(\high^{\mathrm{pred}}\mid\text{non-target})=q,
$
and \(0<q<p<1\). Then the optimal policy is asymptotically a
two-threshold policy. Define
\[
\tau_{\high}
=
\exp\left(-\frac{1-p}{1-q}\right)
\left(\frac{q}{p}\right)^{1/(1-q)}
\qquad\text{and}\qquad
\tau_{\low}
=
\exp\left(-\frac{1-p}{1-q}\right).
\]
In arrival order, the policy is:

\begin{itemize}
    \item For the first \(\tau_{\high}n\) candidates, \pass\ regardless
    of the signals.

    \item Between rounds \(\tau_{\high}n\) and \(\tau_{\low}n\),
    \select\ the first candidate receiving both
    \(\high^{\mathrm{bsf}}\) and \(\high^{\mathrm{pred}}\).

    \item After round \(\tau_{\low}n\), \select\ the first candidate
    receiving \(\high^{\mathrm{bsf}}\), regardless of the prediction.
\end{itemize}
If the policy reaches the last candidate, it accepts.

The limiting optimal success probability is
\begin{equation}
\label{eq:static-prediction-value}
V(p,q)
=
\exp\left(-\frac{1-p}{1-q}\right)
\left(\frac{q}{p}\right)^{q/(1-q)}.
\end{equation}
In particular, under symmetric prediction accuracy \(q=1-p\),
\[
\tau_{\high}
=
\left(\frac{1-p}{p}\right)^{1/p}e^{1-1/p},
\qquad
\tau_{\low}=e^{1-1/p}, \qquad V(p,1-p)
=
\left(\frac{1-p}{p}\right)^{1/p-1}e^{1-1/p}.
\]
\end{corollary}

\paragraph{Visualizing Impact of Step-Function Improvements.} Finally, we consider some interesting examples of time-varying predictions and, using the approach above, we compute and visualize the optimal policy. As in \cite{DLLV24}, we focus on the symmetric case where the true positive rate equals its true negative rate ($p_r = 1 - q_r$). This allows us to characterize the prediction quality using just $p_r$.

Now, assume that the interviewer is expecting an expert to help with the interviewing process, but this expert will arrive late (e.g., at some round $\overline{r}\leq 0.5n$). Should the interviewer wait for them before accepting any candidate, even if they receive a $\high^\text{bsf}$ signal? The answer depends on how good the expert is and how late they will arrive. This is equivalent to having a prediction with $p_r = 0.5$ for rounds $r> \overline{r}$ (random noise), which switches to some higher $p_r$ for $r \leq \overline{r}$. 

\begin{figure}[h]\centering\includegraphics[width = 0.49 \textwidth]{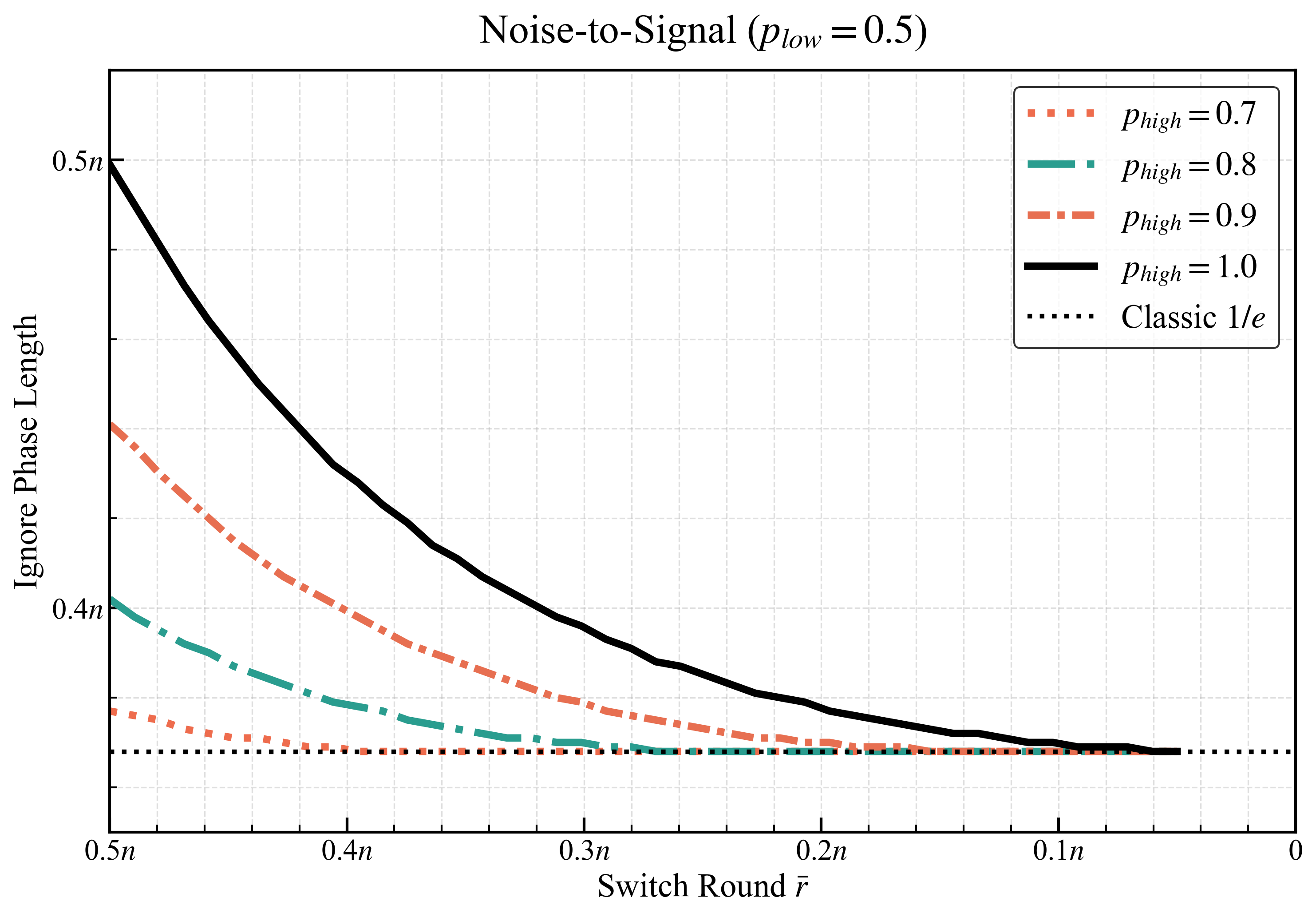}\includegraphics[width = 0.49 \textwidth]{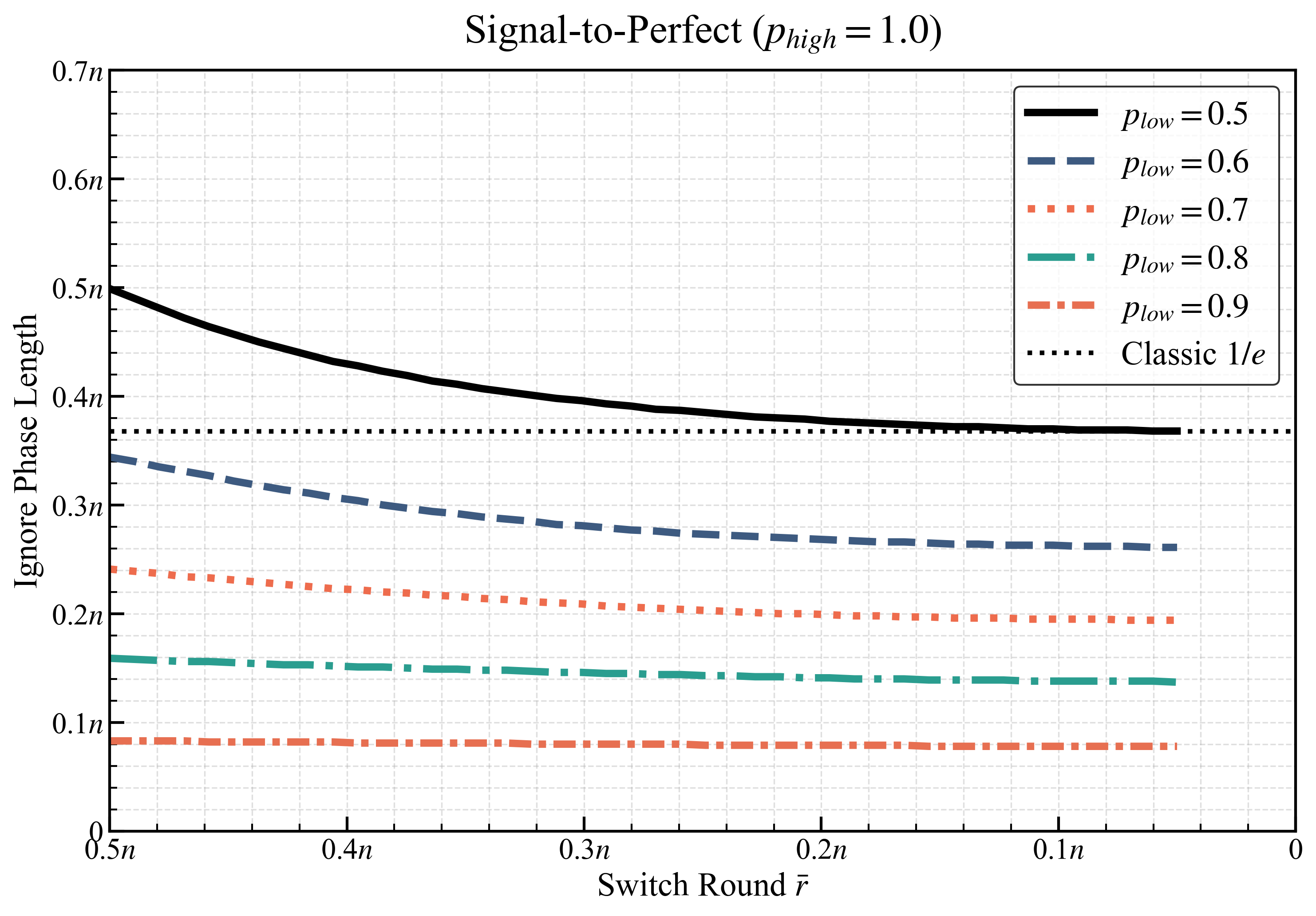}\caption{These plots demonstrate the initial \observe\ phase length ($y$-axis) of the optimal policy for each type of prediction (curve determines the $p_\text{low}$ and the $p_\text{high}$ and the $x$-axis determines the round $\overline{r}$ at which the transition from $p_\text{low}$ to $p_\text{high}$ takes place. 
For example, the $p_\text{high} = 1.0$ curve on the left corresponds to a transition from $0.5$ to $1.0$ and the plot suggests that if this transition happens at round $\overline{r}=0.5 n$, then the policy will reject approximately the first $0.5n$ candidates. In other words, the interviewer will wait until about the time the expert arrives before hiring anyone. However, as $\overline{r}$ decreases (i.e., the ``expert'' comes increasingly late), the initial rejection period approaches the classic secretary cutoff of $n/e$ candidates.
}\label{fig:time_varying}\end{figure}

Motivated by this example, we consider a broad family of predictions each of which switches from some $p_\text{low}$ value to some $p_\text{high}$ value at some round $\overline{r}\leq 0.5n$.
In \cref{fig:time_varying}, we visualize the optimal policy for some of the examples. The $y$-axis quantifies the length of their initial \observe\ phase (i.e., the number of candidates that they reject before either advice label can lead to acceptance). This visualization captures predictions of two forms:
\begin{itemize}\item \textbf{Noise-to-Signal:} from random noise ($p_{\text{low}} = 0.5$) to informative advice ($p_{\text{high}} > 0.5$).
\item \textbf{Signal-to-Perfect:} from an imperfect classifier ($p_{\text{low}} < 1$) to an oracle ($p_{\text{high}} = 1$).\end{itemize}

\bibliographystyle{unsrtnat}
\bibliography{arxiv/refs}

@inproceedings{CCDN21,
  author       = {Jos{\'{e}} Correa and
                  Andr{\'{e}}s Cristi and
                  Paul Duetting and
                  Ashkan Norouzi{-}Fard},
  editor       = {Marina Meila and
                  Tong Zhang},
  title        = {Fairness and Bias in Online Selection},
  booktitle    = {Proceedings of the 38th International Conference on Machine Learning,
                  {ICML} 2021, 18-24 July 2021, Virtual Event},
  series       = {Proceedings of Machine Learning Research},
  volume       = {139},
  pages        = {2112--2121},
  publisher    = {{PMLR}},
  year         = {2021}
}

@misc{KDBHM26,
      title={The Secretary Problem with Predictions and a Chosen Order}, 
      author={Helia Karisani and Mohammadreza Daneshvaramoli and Hedyeh Beyhaghi and Mohammad Hajiesmaili and Cameron Musco},
      year={2026},
      eprint={2601.07482},
      archivePrefix={arXiv},
      primaryClass={cs.DS}
}

@article{DLLV24,
  author       = {Paul D{\"{u}}tting and
                  Silvio Lattanzi and
                  Renato Paes Leme and
                  Sergei Vassilvitskii},
  title        = {Secretaries with Advice},
  journal      = {Math. Oper. Res.},
  volume       = {49},
  number       = {2},
  pages        = {856--879},
  year         = {2024}
}

@inproceedings{FT12,
  author       = {Moran Feldman and
                  Moshe Tennenholtz},
  editor       = {Boi Faltings and
                  Kevin Leyton{-}Brown and
                  Panos Ipeirotis},
  title        = {Interviewing secretaries in parallel},
  booktitle    = {Proceedings of the 13th {ACM} Conference on Electronic Commerce, {EC}
                  2012, Valencia, Spain, June 4-8, 2012},
  pages        = {550--567},
  publisher    = {{ACM}},
  year         = {2012}
}

@inproceedings{DLW25,
  author       = {Ke Ding and
                  Bo Li and
                  Fangxiao Wang},
  editor       = {Guodong Long and
                  Michale Blumestein and
                  Yi Chang and
                  Liane Lewin{-}Eytan and
                  Zi Helen Huang and
                  Elad Yom{-}Tov},
  title        = {Distributed Secretary Problem: {A} Case of Two Uneven Queues},
  booktitle    = {Companion Proceedings of the {ACM} on Web Conference 2025, {WWW} 2025,
                  Sydney, NSW, Australia, 28 April 2025 - 2 May 2025},
  pages        = {952--956},
  publisher    = {{ACM}},
  year         = {2025}
}

@article{GKMN08,
author = {Georgiou, Nicholas and Kuchta, Ma\l{}gorzata and Morayne, Micha\l{} and Niemiec, Jaros\l{}aw},
title = {On a universal best choice algorithm for partially ordered sets},
year = {2008},
issue_date = {May 2008},
publisher = {John Wiley \& Sons, Inc.},
address = {USA},
volume = {32},
number = {3},
issn = {1042-9832},
journal = {Random Struct. Algorithms},
month = may,
pages = {263–273},
numpages = {11}
}

@inproceedings{KLVV11,
author = {Kumar, Ravi and Lattanzi, Silvio and Vassilvitskii, Sergei and Vattani, Andrea},
title = {Hiring a secretary from a poset},
year = {2011},
isbn = {9781450302616},
publisher = {Association for Computing Machinery},
address = {New York, NY, USA},
url = {https://doi.org/10.1145/1993574.1993582},
doi = {10.1145/1993574.1993582},
booktitle = {Proceedings of the 12th ACM Conference on Electronic Commerce},
pages = {39–48},
numpages = {10},
location = {San Jose, California, USA},
series = {EC '11}
}

@article{gardner1960mathemagical,
  title={Mathemagical Games},
  author={Gardner, Martin},
  journal={Scientific American},
  volume={202},
  number={2},
  pages={150--156},
  year={1960}
}

@article{dynkin1963optimum,
  title={The optimum choice of the instant for stopping a Markov process},
  author={Dynkin, Eugene B},
  journal={Soviet Mathematics},
  volume={4},
  pages={627--629},
  year={1963}
}

@article{gilbert1966recognizing,
  title={Recognizing the maximum of a sequence},
  author={Gilbert, John P and Mosteller, Frederick},
  journal={Journal of the American Statistical Association},
  volume={61},
  number={313},
  pages={35--73},
  year={1966},
  publisher={Taylor \& Francis}
}

@inproceedings{kaplan2020competitive,
  title={Competitive analysis with a sample and the secretary problem},
  author={Kaplan, Haim and Naori, David and Raz, Danny},
  booktitle={Proceedings of the 2020 ACM-SIAM Symposium on Discrete Algorithms (SODA)},
  pages={2082--2095},
  year={2020},
  organization={SIAM}
}

@inproceedings{correa2020secretary,
  title={The secretary problem with independent sampling},
  author={Correa, Jos{\'e} and Cristi, Andr{\'e}s and Feuilloley, Laurent and Oosterwijk, Tim and Tsigonias-Dimitriadis, Alexandros},
  booktitle={Proceedings of the 2020 ACM-SIAM Symposium on Discrete Algorithms (SODA)},
  year={2020},
  organization={SIAM}
}

@article{hlynka1988secretary,
  title={The secretary problem for a random walk},
  author={Hlynka, Myron and Sheahan, JN},
  journal={Stochastic Processes and their Applications},
  volume={28},
  number={2},
  pages={317--325},
  year={1988},
  publisher={Elsevier}
}

@article{dutoit2009selling,
  title={Selling a stock at the ultimate maximum},
  author={Du Toit, Jacques and Peskir, Goran},
  journal={The Annals of Applied Probability},
  volume={19},
  number={3},
  pages={983--1014},
  year={2009},
  publisher={Institute of Mathematical Statistics}
}

@article{yam2009two,
  title={Two rationales behind the `buy-and-hold or sell-at-once' strategy},
  author={Yam, Sheung Chi Phillip and Yung, Siu Pang and Zhou, W},
  journal={Journal of Applied Probability},
  volume={46},
  number={3},
  pages={651--668},
  year={2009}
}

@inproceedings{lykouris2018competitive,
  title={Competitive caching with machine learned advice},
  author={Lykouris, Thodoris and Vassilvitskii, Sergei},
  booktitle={International Conference on Machine Learning (ICML)},
  pages={3296--3305},
  year={2018},
  organization={PMLR}
}

@inproceedings{purohit2018improving,
  title={Improving online algorithms via ML predictions},
  author={Purohit, Manish and Svitkina, Zoya and Kumar, Ravi},
  booktitle={Advances in Neural Information Processing Systems (NeurIPS)},
  pages={9661--9670},
  year={2018}
}

@article{antoniadis2020secretary,
  title={Secretary and online matching problems with machine learned advice},
  author={Antoniadis, Antonios and Gouleakis, Themis and Kleer, Pieter and Kolev, Pavel},
  journal={Advances in Neural Information Processing Systems (NeurIPS)},
  volume={33},
  year={2020}
}

@article{buchbinder2014secretary,
  title={Secretary problems via linear programming},
  author={Buchbinder, Niv and Jain, Kamal and Singh, Mohit},
  journal={Mathematics of Operations Research},
  volume={39},
  number={1},
  pages={190--206},
  year={2014},
  publisher={INFORMS}
}

@article{fujii2023secretary,
  title={The secretary problem with predictions},
  author={Fujii, Kaito and Yoshida, Yuichi},
  journal={Mathematics of Operations Research},
  year={2023},
  publisher={INFORMS}
}

\appendix
\section{Missing Proofs from \cref{sec:opt_policy}}\label{app:structural}

\subsection{Proof of \cref{thm:backwardinduction}}
\begin{proof}
First we have $G_1 = 1 \cdot g_1 = 1$ by \cref{def:opt_success}. For the rest of the analysis, we fix some round $r\geq2$ and condition on $\mathcal{E}_r$ being true, i.e., the target arriving in one of the last $r$ rounds.

By the random arrival assumption, the probability of the candidate being in round $r$ is $1/r$, and being in one of the last $r-1$ round is $(r-1)/r$. By definition of $f_r$ and $k_r$, the probability of receiving a \high\ and \low\ signal, respectively, is
\[\p[\high] = \frac{1}{r}(1-k_r) + \frac{r-1}{r}f_r, \quad \p[\low] = \frac{1}{r}k_r + \frac{r-1}{r}(1-f_r).\]

We now compute the final success rate of different decisions given the value of the received signal. Let ``$\win$'' denote the event that we successfully select the target candidate, and ``target candidate'' denote the event that the target is in round $r$.

When seeing \high, by the random arrival assumption, 
we have:
\[\p[\win \mid \text{\select\ on  \high}] = \frac{\p[\text{target candidate}  \cap \high]}{\p[\high]} = \frac{\frac{1}{r}(1-k_r)}{\frac{1}{r}(1-k_r) + \frac{r-1}{r}f_r}\]
\[\p[\win \mid \text{\pass\ on \high}] =\frac{\p[\text{not target candidate} \cap \high]}{\p[\high]} \cdot g_{r-1}= \frac{\frac{r-1}{r}f_r \cdot g_{r-1}}{\frac{1}{r}(1-k_r) + \frac{r-1}{r}f_r}.\]
Similarly, when seeing \low:
\[\p[\win \mid \text{\select\ on \low}] = \frac{\frac{1}{r}k_r}{\frac{1}{r}k_r + \frac{r-1}{r}(1-f_r)}, \quad
\p[\win \mid \text{\pass\ on \low}] = \frac{\frac{r-1}{r}(1-f_r) \cdot g_{r-1}}{\frac{1}{r}k_r + \frac{r-1}{r}(1-f_r)}.\]
For each signal, the optimal policy chooses whichever action maximizes the conditional probability of selecting the target. Thus \(g_r\) satisfies
\begin{align*}
g_r &= \p[\high] \cdot \max\left\{\p[\win \mid \text{\select\ on  \high}],~ \p[\win \mid \text{\pass\ on \high}]\right\} \\
&\quad + \p[\low] \cdot \max\left\{\p[\win \mid \text{\select\ on \low}],~ \p[\win \mid \text{\pass\ on \low}]\right\}.
\end{align*}

Substituting \( \p[\high] \) and \( \p[\low] \):
\begin{align*}
g_r &= \left(\frac{1}{r}(1-k_r) + \frac{r-1}{r}f_r\right) \cdot \max\left[\frac{\frac{1}{r}(1-k_r)}{\frac{1}{r}(1-k_r) + \frac{r-1}{r}f_r},~ \frac{\frac{r-1}{r}f_r \cdot g_{r-1}}{\frac{1}{r}(1-k_r) + \frac{r-1}{r}f_r}\right] \\
&\quad + \left(\frac{1}{r}k_r + \frac{r-1}{r}(1-f_r)\right) \cdot \max\left[\frac{\frac{1}{r}k_r}{\frac{1}{r}k_r + \frac{r-1}{r}(1-f_r)},~ \frac{\frac{r-1}{r}(1-f_r) \cdot g_{r-1}}{\frac{1}{r}k_r + \frac{r-1}{r}(1-f_r)}\right].
\end{align*}
After simplifying, we get:
\begin{align*}
g_r & = \max\left[\frac{1}{r}1-k_r,~ \frac{r-1}{r}f_r \cdot g_{r-1}\right] + \max\left[\frac{1}{r}k_r,~  \frac{r-1}{r}(1-f_r)\cdot g_{r-1}\right] \\
    G_r = r \cdot g_r &= \max\left[1-k_r,~ f_r \cdot G_{r-1}\right] + \max\left[k_r,~ (1-f_r)\cdot G_{r-1}\right].\qedhere
\end{align*}
\end{proof}

\subsection{Proof of \cref{obs:flip}}
\begin{proof}
If for some \(r\) we have $k_r + f_r > 1$, we can just ``flip'' the signal in that round $r$, leading to new error rates $f'_r$ and $k'_r$ such that $f'_r+k'_r\leq 1$. Specifically, if we let:
\[
\text{\high}' = \text{(original \low)},
\qquad
\text{\low}'  = \text{(original \high)},
\]
then the new error–rates satisfy 
\begin{align*}
    f'_r
&= \p[\text{\high}'\mid \text{target is among the last } r-1 \text{ candidates}]\\
&= 1 - \p[\text{original \high}\mid \text{target is among the last } r-1 \text{ candidates}]
= 1 - f_r,
\end{align*}
\begin{align*}
    k'_r
&= \p[\text{\low}'\mid \text{current candidate is the target}]\\
&= 1 - \p[\text{original \low}\mid \text{current candidate is the target}]
= 1 - k_r.
\end{align*}
Hence
\[
k'_r + f'_r = (1-k_r) + (1-f_r) = 2 - (k_r + f_r) ~\Rightarrow~ k'_r + f'_r < 1. 
\]
Every stopping policy for the original signals corresponds bijectively to one for the flipped signals (simply swap “\select\ on \high” with “\select\ on \low”). This relabeling preserves the probability of selecting the target candidate. Therefore, we assume \(k_r + f_r \le 1\) for all \(r\) without loss of generality.
\end{proof}

\subsection{Proof of \cref{thm:optimalpolicy}}
\begin{proof}
By \cref{obs:flip}, we can wlog assume $k_r + f_r \leq 1$, we then have
    \[\max\{k_r, (1-f_r) \cdot G_{r-1} \} = (1-f_r) \cdot G_{r-1},\]
    implying that the optimal policy will never accepts \low. In addition, the recursion simplifies to:
    \[G_r = G_{r-1} + \max\{1-k_r-f_r\cdot G_{r-1}, 0\}.\]
    Note that \select\ is the better option when $1-k_r - f_r \cdot G_{r-1} \geq 0$. 
\end{proof}

\subsection{Exchanging consecutive rounds}

\begin{lemma}\label{claim:permute}
Suppose two instances with no false negatives have the same false-positive rates at rounds $r>s$. If $G'_s\le G_s$, then $G'_n\le G_n$.
\end{lemma}
\begin{proof}
By \eqref{eq:special_case_Gr}, the update at rate $f$ is
\[
T_f(x)=\max\{x,\,1+(1-f)x\}.
\]
Both terms are nondecreasing in $x$ for $0\le f\le1$. Applying the same updates from $s+1$ through $n$ preserves the inequality.
\end{proof}

\section{Missing Proofs from \cref{sec:two_interviewers}}\label{app:disjoint}

\subsection{Proof of \cref{obs:parallel-alternating}}
\begin{proof}
Write $n=2m$, so that each interviewer evaluates $m$ candidates. Under
the alternating assignment, the first candidate evaluated by each
interviewer has false-positive rate $1$, the second has false-positive
rate $1/2$, and so forth. Thus, in arrival order, the induced signal
vectors are
\[
\mathbf f_{\mathrm{alt}}
=
\left(
1,1,\frac12,\frac12,\ldots,\frac1m,\frac1m
\right)
=
\left(
1,1,\frac12,\frac12,\ldots,\frac{2}{n},\frac{2}{n}
\right),
\qquad
\mathbf k=\mathbf 0.
\]
The false-positive rates are weakly decreasing in arrival order.
Thus \cref{lem:threshold_optimality} allows us to restrict attention to threshold policies. Let $\tau\in(0,1)$ denote the
fraction of each interviewer's candidates that the policy initially
ignores.

Suppose that the target arrives at normalized time $x\geq\tau$. By that
time, each interviewer has evaluated $xm+O(1)$ candidates. For either
interviewer, the probability of observing no best-so-far candidate
between local times $\tau m$ and $xm$ is asymptotically
\[
\prod_{\ell=\lfloor \tau m\rfloor+1}^{\lfloor xm\rfloor}
\left(1-\frac1\ell\right)
=
\frac{\lfloor \tau m\rfloor}{\lfloor xm\rfloor}
=
\frac{\tau}{x}+o(1).
\]
The two interviewers evaluate disjoint random sets of candidates, so
their local relative orders are independent. Reaching the target
without having selected an earlier false positive therefore has
probability
\[
\left(\frac{\tau}{x}\right)^2+o(1).
\]
Because the target is uniformly distributed among the $n$ positions,
its normalized arrival time is asymptotically uniform on $[0,1]$.
Consequently, the success probability of the threshold policy is
\begin{align*}
P_{\mathrm{alt}}(\tau)
=
\int_{\tau}^{1}
\left(\frac{\tau}{x}\right)^2\,dx
=
\tau^2\int_{\tau}^{1}x^{-2}\,dx
=
\tau-\tau^2.
\end{align*}
Differentiating gives
\[
P_{\mathrm{alt}}'(\tau)=1-2\tau,
\qquad
P_{\mathrm{alt}}''(\tau)=-2<0.
\]
Hence the unique maximizer is $\tau^*=1/2$, and
\[
P_{\mathrm{alt}}^*
=
P_{\mathrm{alt}}\left(\frac12\right)
=
\frac12-\frac14
=
\frac14. \qedhere
\]
\end{proof}

\subsection{Proof of \cref{thm:optimalassignment}}
\begin{proof}[Proof of \cref{thm:optimalassignment}]
By \cref{thm:2assignment-nonoverlap}, it suffices to evaluate the two-block assignment with the unassigned rounds first. We compute its value using $H$, whose normalized value differs from $G_n/n$ by at most $1/n$.

Consider one block of $m$ interviews with continuation value $V\ge1$ after the block. By the threshold argument of \cref{lem:threshold_optimality}, the optimal policy rejects an initial number $j$ of candidates in the block and then selects on a \high\ signal: the false-positive rate decreases in arrival order, as does the continuation value. For $1\le j\le m$, telescoping the accepting updates as in \cref{lem:segment_value} gives the block value
\[
\frac{j}{m}V+j\sum_{i=j}^{m-1}\frac1i .
\]
Indeed, the update for local interview $i+1$ is $x\mapsto 1+i x/(i+1)$ when selecting on \high. The case $j=0$ gives value $1$, since the first interview always produces a \high\ signal.

Write $\tau=j/m$. The integral comparison for $1/x$ gives
\[
0\le j\sum_{i=j}^{m-1}\frac1i-j\log(m/j)\le1.
\]
Thus, if $V/m\to v$, the normalized block values converge uniformly over the threshold grid to $F_v(\tau)=\tau(v+\log(1/\tau))$, extended by $F_v(0)=0$. For $0\le v<1$, its unique maximum is at $\tau=e^{v-1}$, with value $e^{v-1}$. Uniform convergence and the vanishing grid spacing give convergence of both the optimal value and the maximizing threshold fraction.

The final block has $V=H_0=1$, hence $v=0$. Its limiting threshold and value per interview are both $e^{-1}$. The first block consequently has $v=e^{-1}$, giving threshold and value per interview $e^{-(1-e^{-1})}$. The same limits hold for the true terminal condition: in the final block its last-round update changes each threshold's value by at most $1$, and all earlier policy updates are $1$-Lipschitz. The unassigned prefix leaves the resulting value unchanged. Multiplying the first block's value per interview by $m/n=q$ gives the asserted success probability.
\end{proof}

\section{Missing Proofs from \cref{sec:overlap}}\label{app:overlap}

\subsection{Proof of \cref{thm:optimaljoint}}
\begin{proof}[Proof of \cref{thm:optimaljoint}]
By \cref{lem:bc-zero}, for $q\le q_2$ we can set $b=c=0$. Write $x=m/q$, $y=a/q$, and $h=x+y$. The time constraint imposes $x\ge\delta$, while the quota constraints give $x\le h\le1$. Define
\[
 w(x)=-\frac{x}{1-x}\log(x(2-x)),\qquad h_*(x)=\exp(w(x)-1).
\]
With continuous endpoint values, the objective divided by $q$ becomes
\[
 h\log(1/h)+x\log(2-x)+(h-x)w(x).
\]
For fixed $x$ it is strictly concave in $h$, so its maximum is at $h=\max\{x,h_*(x)\}$. Indeed, putting $d=1-x$, the bound $-\log(1-d^2)\le d^2/(1-d^2)$ gives $0\le w(x)\le d/(1+d)\le1/2$ and hence $h_*<1$. It suffices to maximize over $\delta\le x\le s_0$: by the first bound in the lemma, $x\ge s_0$ is dominated by the feasible point $x=h=s_0$.

We show that the resulting one-variable objective has a unique unconstrained maximizer $\mu$ and decreases thereafter. When $h_*\ge x$ the profile is
\[
 g(x)=h_*(x)+x\bigl(\log(2-x)-w(x)\bigr).
\]
When $h_*\le x$ it is $k(x)=x\log((2-x)/x)$. These functions have the same value and derivative at a switch. To see the shape of $g$, note that $w''<0$ on $(0,1)$. Indeed,
\[
 w(x)=\int_0^1\frac{d(1-d)}{1-td^2}\,dt .
\]
The second derivative of the integrand in $d$ is
$-2[1-3d(1-d)t-d^3t^2]/(1-td^2)^3<0$, since the bracket is at least $(1-d)^3$. Also
\[
 w'(x)=\frac{-\log(x(2-x))}{(1-x)^2}-\frac{2}{2-x},
 \qquad 0<w'(1/8)<1 .
\]
On $0<x\le1/8$, $h_*\ge1/e>x$ and $w'>0$. Hence
\[
 g'=(h_*-x)w'+\log(2-x)-x/(2-x)-w>0,
\]
using $\log(15/8)>1/15+1/2$. On $1/8\le x\le s_0<27/50$, concavity gives $w'<1$, and $-\log(1-d^2)\ge d^2$ gives $w'\ge-x/(2-x)>-2/5$. Thus $h_*-x$ is strictly decreasing there. On its nonnegative part,
\[
 g''=h_*(w')^2-2w'+(h_*-x)w''-\frac{4-x}{(2-x)^2}<0:
\]
the first two terms are at most $24/25$, and $(4-x)/(2-x)^2\ge1$. On the other part $k''<0$ directly. At $s_0$ we have $h_*=(2-s_0)\exp(-1-J(s_0))<s_0$ and $k'(s_0)=-s_0/(2-s_0)<0$. The profile therefore has a unique maximum in $(1/8,s_0)$. It occurs with $h_*>x$: indeed, $g'(2/5)<0$ and $h_*(2/5)>2/5$ by direct substitution. Consequently the maximizer subject to $x\ge\delta$ is $x=\max\{\mu,\delta\}$, with $y=\max\{h_*(x)-x,0\}$.

\paragraph{Regime 1.}
When the time constraint is slack, homogeneity allows us to write $m=xq$ and $a=yq$. On the face $b=c=0$, division by $q$ reduces \eqref{eq:overlap-closed-objective} to
\begin{equation}\label{eq:overlap-scale-objective}
\psi(x,y)
=(x+y)\ln\frac{1}{x+y}
+x\ln(2-x)
+\frac{xy}{1-x}\ln\frac{1}{x(2-x)}.
\end{equation}
Solving $g'(\mu)=0$ numerically and setting $\alpha=h_*(\mu)-\mu$ gives
\[
(x^*,y^*)=(\mu,\alpha)
\approx(0.3531286,0.1414268),
\qquad \psi(\mu,\alpha)\approx0.5662311.
\]
The two quota equalities give $u=(1-\mu-\alpha)q$ and $v=(1-\mu)q$. The evaluated phases have total length $(2-\mu)q$, so this solution remains feasible until
\[
(2-\mu)q_1=1,
\]
which yields the stated $q_1$.

\paragraph{Regime 2.}
For $q_1<q<q_2$, the profile is decreasing on $x\ge\delta>\mu$, so $x=\delta$ and $m=q\delta=2q-1$. The two quota equalities give
\[
u=1-q-a,\qquad v=1-q.
\]
Substitution into \eqref{eq:overlap-closed-objective} leaves the strictly concave one-variable function
\begin{equation}\label{eq:overlap-regime-two-objective}
\phi_q(a)
=(m+a)\ln\frac{q}{m+a}
+m\ln\frac1q
+\frac{am}{1-q}\ln\frac{q^2}{m},
\qquad m=2q-1.
\end{equation}
Indeed,
\[
\phi_q'(a)=
\ln\frac{q}{m+a}-1
+\frac{m}{1-q}\ln\frac{q^2}{m},
\qquad
\phi_q''(a)=-\frac{1}{m+a}<0.
\]
Solving $\phi_q'(a)=0$ and imposing $a\ge0$ gives exactly \eqref{eq:overlap-regime-two-a}. The unconstrained solution reaches $a=0$ at $q\approx0.662804$. Thereafter $m=2q-1$ and $a=0$ until $m$ reaches the classic threshold $1/e$, which occurs at
\[
2q_2-1=\frac1e.
\]

\paragraph{Regime 3.}
For $q\ge q_2$, the quota is sufficient to jointly observe an initial
fraction $x$ of the candidates and divide all remaining candidates
equally between two solo \accept\ phases. Each interviewer then uses
\[
x+\frac{1-x}{2}=\frac{1+x}{2}
\]
of its quota.

Let $M$ be the maximum candidate in the joint \observe\ phase. The
policy selects the first candidate in the $A_T$ phase that exceeds $M$. If
the policy reaches the $B_T$ phase, then every candidate in the $A_T$
phase was below $M$. Hence $B$ can continue using the same threshold
$M$ without any relevant loss of information. Overall, the policy
selects the first candidate after the initial observation phase that
exceeds $M$, exactly as in the classical secretary problem.

The success probability is therefore
\[
x\ln\frac{1}{x},
\]
which is maximized at $x=1/e$ and has value $1/e$. The corresponding
quota requirement is
\[
\frac{1+x}{2}
=
\frac{1+e^{-1}}{2}
=
q_2.
\]
Thus, this schedule is feasible for every $q\ge q_2$ and attains the
classical secretary upper bound $1/e$, so no schedule can perform better.
In this regime, additional quota beyond $q_2$ provides no value as the performance is limited by the information structure, not the interview capacity.
\end{proof}

\subsection{Verification of the inequalities in \cref{lem:bc-zero}}\label{app:overlap-verification}

The accompanying Python script checks the polynomial bound and both bounds on the face $m=0$. From the directory containing \path{arxiv-paper.tex}, run
\begin{center}
\verb|python3 anc/check_lemma_5_10.py|
\end{center}
The computation uses SymPy for exact rational arithmetic and mpmath for interval arithmetic. The results below were obtained with SymPy~1.14.0 and mpmath~1.3.0.

\paragraph{Polynomial bound.}
To cover $\mathcal R$, write $s=27x/50$, $a+b=3(2-s)y/8$, and $b=(a+b)z$, with $x,y,z\in[0,1]$. Split the $z$ interval at $1/2$ and rescale each half to $[0,1]$. On each resulting cube, the script expands $P-s^2/16$ in the tensor-product Bernstein basis, using the identity
\[
    x^k=\sum_{i=k}^n\frac{\binom{i}{k}}{\binom{n}{k}} B_i^n(x),
    \qquad B_i^n(x)=\binom{n}{i}x^i(1-x)^{n-i}.
\]
All $384$ coefficients on each cube are nonnegative. Since every basis function is nonnegative on the closed cube, this proves the bound throughout $\mathcal R$.

\paragraph{Bounds on the face $m=0$.}
Let $h(x)=x\log x$, with $h(0)=0$, and put $K=s+a$, $L=s+b$, $U=s+a+b$, $T=2-s$, and $w=\log(T/(1+b))$. On substituting $m=0$, $c=s$ into the normalized objective, we obtain
\[
 F_0=h(U)-h(a+b)-h(K)-s\log(1+b)+bKw
       -\frac{a}{1-s}\bigl(Lw+h(L)\bigr).
\]
The script bounds $F_0-9/16$ on $0\le s\le2/5$ and $F_0-s\log(T/s)$ on $2/5\le s\le27/50$. Each check starts with $a,b\in[0,1]$ and discards a box only when the whole box violates a quota or when its difference has a strictly negative upper bound. It encloses $h$ using the endpoint values and the minimum at $1/e$ whenever this point lies in the interval. On boxes where the logarithms are differentiable, the script also uses the value at the center and interval bounds for the three partial derivatives. It bisects the longest coordinate of every remaining box. With outward-rounded interval arithmetic at 32 decimal digits, the two checks certify strict negativity on $5{,}197$ and $796$ boxes, respectively. Both checks include $s=2/5$. The following pages record the separate \hyperlink{reduction-output.3}{Mathematica verification}.



# Inequality checks

The two checks below cover the stated continuous domains. Evaluate the runner in a fresh Mathematica kernel and save the notebook with its output.

## 1. Polynomial bound

$$\begin{aligned} P(s,a,b) = {} & (s+a)(1+b)(s+b)\,[(2-s)-(s+a+b)(s+2b)]^2 \\ & + b(2-s)^2\,[(s+b)(1+b)(1+s+a+b)-(s+a+b)^2(1+s+b)]. \end{aligned}$$

Domain: $0 \le s \le 27/50, \quad a,b \ge 0, \quad a+b \le 3(2-s)/8.$

Required bound: $P(s,a,b) \ge s^2/16$ throughout this domain.

## 2. Boundary bounds

Let $h(x)=x \log x$ for $x>0$ and $h(0)=0$. All logarithms are natural.

$$\begin{aligned} F_0(s,a,b) = {} & h(s+a+b)-h(a+b)-h(s+a)-s \log(1+b) \\ & + b(s+a) \log((2-s)/(1+b)) \\ & + a/(1-s)\,[(s+b) \log((1+b)/(2-s))-h(s+b)]. \end{aligned}$$

Domain: $0 \le a,b \le 1-s.$

Required bounds:

$F_0(s,a,b) < 9/16$ for $0 \le s \le 2/5$;

$F_0(s,a,b) < s \log((2-s)/s)$ for $2/5 \le s \le 27/50$.

Both bounds are required at $s=2/5$. The implementation proves the stronger statements with $a \ge 0$, so the displayed feasible domain is covered.

## Run the checks

Evaluate this cell with Shift+Enter. Success requires PolynomialBound → "PASS" and both entries of BoundaryBounds → "PASS". The printed interval bounds must be strictly negative. A failure, aborted run, or unevaluated result does not establish the claims.

Verification output for Lemma 5.10 (maximizing face)



In[115]:=

```
Module[{sourceCells, sourceCell, sourceText, sourceStream, result},
  sourceCells = Cells[EvaluationNotebook[], CellTags -> "EmbeddedVerifierSource"];
  If[Length[sourceCells] =!= 1,
    Return[Failure["NotebookSource", <|"Message" ->
      "Exactly one embedded verifier source cell was required."|>]]
  ];
  sourceCell = NotebookRead[First[sourceCells]];
  If[!MatchQ[sourceCell, Cell[_String, "Program", ___]],
    Return[Failure["NotebookSource", <|"Message" ->
      "The embedded source was not a plain-text Program cell."|>]]
  ];
  sourceText = First[sourceCell];
  sourceStream = StringToStream[sourceText];
  If[Head[sourceStream] =!= InputStream,
    Return[Failure["NotebookSource", <|"Message" ->
      "The in-memory source stream could not be opened."|>]]
  ];
  result = CheckAbort[Get[sourceStream], Close[sourceStream]; Abort[]];
  Close[sourceStream];
  If[AssociationQ[result] && result["Status"] === "PASS",
    <|"PolynomialBound" -> result["ReductionPolynomial"]["Status"],
      "BoundaryBounds" -> <|
        "0 <= s <= 2/5" -> result["ReductionIntervalBounds"]["Claim1"]["Status"],
        "2/5 <= s <= 27/50" -> result["ReductionIntervalBounds"]["Claim2"]["Status"]|>,
      "KernelVersion" -> result["KernelVersion"]|>,
    result
  ]
]
```

Wolfram kernel: 15.0.1 for Mac OS X ARM (64-bit) (July 2, 2026)

Certificate revision: 1.1 (exact endpoint handling)

Checking the polynomial bound and both boundary bounds.

Scope: two inequality checks. The analytic reduction is given in the manuscript.

Reduction polynomial, w in $\left\{0, \frac{1}{2}\right\}$: 384 coefficients; 24 zero; 360 positive; smallest positive = $\frac{1\,799\,275\,597\,073\,559}{262\,144\,000\,000\,000\,000}$

Reduction polynomial, w in $\left\{\frac{1}{2}, 1\right\}$: 384 coefficients; 18 zero; 366 positive; smallest positive = $\frac{243}{4900}$

CERTIFIED Reduction polynomial: P >= s^2/16 on the entire stated region.

In particular P>0 whenever s>0, including every affine-half boundary.

Reduction baseline: PASS; exact rational lower margin=$\frac{158\,951\,963}{196\,239\,590\,352}$

Reduction interval arithmetic regressions: PASS; cases=17, initial root boxes=2

Reduction interval claim 1: PASS; boxes=1857, leaves=929, largest leaf upper difference=$-1.26318490325 \times 10^{-6}$

Reduction interval claim 2: PASS; boxes=293, leaves=147, largest leaf upper difference=-0.0000488773087508

PASS: REDUCTION COMPUTATIONAL CHECKS

Out[115]=

```
<|PolynomialBound → PASS,
 BoundaryBounds → <|0 <= s <= 2/5 → PASS, 2/5 <= s <= 27/50 → PASS|>,
 KernelVersion → 15.0.1 for Mac OS X ARM (64-bit) (July 2, 2026)|>
```

# Implementation



\section{Missing Proofs from \cref{sec:more_signals}}\label{app:withprediction}
\subsection{Proof for \cref{thm:multiplesignal}}
\begin{proof}We proceed by analyzing the decision process at round $r\ge2$. We assume the target is among the last $r$ candidates. We condition throughout on an attainable history $H_r=h$. Its likelihood is the same for every remaining target position, since in each earlier round the target was still to come. For any subset of experts $S \subseteq E$, let $\sigma_S$ denote the specific signal profile where all experts $e \in S$ report \high\ and all experts $e \notin S$ report \low.

First, by the random arrival assumption, the current candidate is the target with probability $1/r$, and the target is among the remaining $r-1$ candidates with probability $(r-1)/r$.We compute the marginal probability of observing the signal profile $\sigma_S$. Assuming the signals of different experts are conditionally independent given this history and any fixed remaining target position, we have:$$\p[\sigma_S \mid \text{Target}] = \prod_{e \in S} (1 - k^e_r) \prod_{e \notin S} k^e_r, \quad 
\p[\sigma_S \mid \text{Non-Target}] = \prod_{e \in S} f^e_r \prod_{e \notin S} (1 - f^e_r).$$Thus, the total probability of observing $\sigma_S$ is:$$\p[\sigma_S] = \frac{1}{r} \p[\sigma_S \mid \text{Target}] + \frac{r-1}{r} \p[\sigma_S \mid \text{Non-Target}].$$We now compute the success probability of the decisions \select\ or \pass\ given the observed signal profile $\sigma_S$. The conditional expressions below are used only when $\p[\sigma_S]>0$. Profiles of probability zero contribute zero to the sum.
\begin{itemize}\item \select: We win if the current candidate is the target.$$ \p[\win \mid \select, \sigma_S] = \frac{\frac{1}{r} \p[\sigma_S \mid \text{Target}]}{\p[\sigma_S]}.
$$\item \pass: We win if the target is in the future and we select them later (probability $g_{r-1}$). Indeed, if the target comes later, the profile has the same likelihood at every later target position, and the remaining signal rates are the same after every attainable history.$$ \p[\win \mid \pass, \sigma_S] = \frac{\frac{r-1}{r} \p[\sigma_S \mid \text{Non-Target}] \cdot g_{r-1}}{\p[\sigma_S]}. $$\end{itemize}The optimal policy maximizes the win probability for every observed signal profile. The value $g_r$ is the sum over all mutually exclusive signal profiles $S \in \mathcal{P}(E)$:$$g_r = \sum_{S \in \mathcal{P}(E)} \p[\sigma_S] \cdot \max\left\{ \p[\win \mid \select, \sigma_S],~ \p[\win \mid \pass, \sigma_S] \right\}.$$Substituting the conditional probabilities, the denominator $\p[\sigma_S]$ cancels out:$$g_r = \sum_{S \in \mathcal{P}(E)} \max\left\{ \frac{1}{r} \p[\sigma_S \mid \text{Target}],~ \frac{r-1}{r} \p[\sigma_S \mid \text{Non-Target}] \cdot g_{r-1} \right\}.$$Multiplying the entire equation by $r$ to normalize ($G_r = r \cdot g_r$) and substituting $G_{r-1} = (r-1) \cdot g_{r-1}$:$$G_r = \sum_{S \in \mathcal{P}(E)} \max\left\{ \p[\sigma_S \mid \text{Target}],~ \p[\sigma_S \mid \text{Non-Target}] \cdot G_{r-1} \right\}.$$Finally, substituting the product definitions of $\p[\sigma_S \mid \text{Target}]$ and $\p[\sigma_S \mid \text{Non-Target}]$ yields the theorem statement:$$G_r = \sum_{S \in \mathcal{P}(E)} \max \left\{ 
\prod_{e \in S} (1 - k^e_r) \prod_{e \notin S} k^e_r, \quad
\prod_{e \in S} f^e_r \prod_{e \notin S} (1 - f^e_r) \cdot G_{r-1} 
\right\}. \qedhere$$
\end{proof}

\end{document}